\documentclass[
    aps,
    prd,
    reprint,
    superscriptaddress,
    nofootinbib
]{revtex4-2}

\usepackage{graphicx}
\usepackage{dcolumn}
\usepackage{bm}
\usepackage{braket}
\usepackage{amsmath}
\usepackage{amssymb}
\usepackage{mathtools}
\usepackage{caption}
\usepackage{subcaption}
\usepackage{booktabs}
\usepackage{multirow}

\usepackage{hyperref}

\begin{document}

\preprint{APS}

\title{Spatially enhanced superposition in a Mexican-Hat potential via the Stern-Gerlach mechanism}

\author{Anom Trenggana}
 \affiliation{Theoretical Physics Laboratory, THEPi (Theoretical High Energy Physics) Division, Faculty of Mathematics and Natural Sciences, Institut Teknologi Bandung, Bandung 40132, West Java, Indonesia}
 
\author{Ryan Rizaldy}
\affiliation{Van Swinderen Institute for Particle Physics and Gravity,
University of Groningen, 9747AG Groningen, the Netherlands}

\author{Andrew Geraci}
\affiliation {Centre for Fundamental Physics, Department of Physics and Astronomy,
Northwestern University, 2145 Sheridan Road, Evanston, IL, USA}

\author{Sougato Bose}

\affiliation{Department of Physics and Astronomy, University College London, London WC1E 6BT, United Kingdom}

\author{Anupam Mazumdar}

\affiliation{Canadian Institute for Theoretical Astrophysics, University of Toronto,
60 St. George St., Toronto, ON M5S 3H8, Canada}

\date{\today}

\begin{abstract}
In this study, we investigate using a Mexican-hat or double-well potential in a Stern–Gerlach Interferometry (SGI) protocol to generate a large spatial superposition in a massive object. The massive object considered in this study is a nanodiamond particle embedded with a nitrogen-vacancy (NV) centre. By employing a double-well potential, we can increase the spatial separation and then return it to its initial condition, allowing the two wave packets to recombine at the end of the protocol. For a nanodiamond with a mass of $10^{-15}\,\mathrm{kg}$, we obtain a maximum spatial superposition distance of $\sim {\cal O}(400)\,\mathrm{\mu m}$ within a protocol duration of $0.305\,\mathrm{s}$. We can still vary this maximum spatial superposition distance by adjusting the width of the double-well potential, or more specifically, the separation between its two minima. In addition to investigating the spatial superposition distance, we also study the interference contrast at the end of the protocol by considering magnetic-field fluctuations, initial-position fluctuations, and initial-velocity fluctuations, which may arise from state preparation. The results show that the nanodiamond's wave function can still recombine when magnetic-field fluctuations or initial-position or initial-velocity deviations are sufficiently small; we quantify them systematically in this paper. We find that we can tolerate the linear magnetic field gradient to be of order $\delta \eta_{nl}/\eta_{nl} \sim 10^{-9}$, and $\delta \eta_{l}/\eta_{l}\sim 10^{-7}$ for the $99\%$ contrast, which is better than our previous studies.
We also quantify the tolerance in the initial position of the nanodiamond to be 
$\delta x<10\times \delta x^{\rm zpf}$ for the Gaussian width of the initial wave packet at the time of initialisation, $2\times 10^{-11}$ m, for $99\%$ contrast in the interference.
\end{abstract}

\maketitle


\section{Introduction}\label{sec1}

Spatial superposition is a fundamental quantum phenomenon in which a particle can occupy a coherent superposition of two or more spatially separated states. Over the past decades, significant experimental progress has been made toward realising and controlling such superpositions in increasingly complex and massive quantum systems, including electrons, atoms, and molecules~\cite{Tonomura, Arndt:1999, Kovachy:2015, Asenbaum:2016djh, Fein:2019, Margalit:2020qcy, Amit:2019, Arndt:2014}.

Spatial superpositions also provide a powerful platform for probing fundamental physics such as testing of the equivalence principle~\cite{Overstreet2018effective,Asenbaum2020atom}. Recently, two adjacent matter-wave interferometers have been proposed to test the massless spin-2 graviton as a quantum mediator of the gravitational interaction between two massive quantum objects. The protocol is known as quantum gravity-induced entanglement of masses (QGEM)~\cite{Bose:2017nin,Marshman:2019sne,Bose:2022czr,Carney:2021vvt,Biswas:2022qto}, see also \cite{Marletto2017gravitationally}~\footnote{The proposal to test the quantum nature of gravity through entanglement was first reported at a symposium~\cite{ICTS}. Extensions include probing the spin-2 nature of the graviton through a quantum analogue of gravitational light bending~\cite{Biswas:2022qto,Carney:2021vvt, Biswas:2026pem}, massive gravitons~\cite{Elahi:2023ozf}, string theory motivated non-local gravity~\cite{Vinckers:2023grv}, and renormalisable quadratic curvature gravity~\cite{vanManen:2026akg}.}

To test the QGEM protocol, we need to maintain a large spatial superposition within time $t\sim 0.1-1$ s for a massive object of 
mass $m\sim 10^{-15}-10^{-14}\,\mathrm{kg}$ for the spatial superposition size of ${\cal O}(1-50) {\rm \mu m}$; see~\cite{Bose:2017nin,Schut:2023hsy,Rizaldy:2026rjz}, meaning a $1-10$~Hz experiment. The timescale is chosen to ensure sufficient gravitational entanglement and to mitigate seismic and relative-acceleration noise~\cite{Bose:2026dag,Toros:2020dbf}.

Recent advances in quantum control, levitation, and interferometric techniques have opened exciting new possibilities for preparing spatial quantum superpositions of increasingly massive objects, pushing the boundaries of quantum mechanics into previously unexplored macroscopic regimes~\cite{Romero-Isart:2017coherent, Scala:2013matter, Romero-Isart:2011,Yin:2013lqs, Bateman:2013bha, Stickler:2018probing, Wan:2015free-nano-object, Pino:2016on-chip, Wood:2021spindynamic, Zhou:2022catapulting, Pedernales:2019motionaldynamical, Marshman:2021constructing, Zhou:2022yvj, Neumeier:2022, Roda-Llordes:2023mqs, Zhou:2024spin, Moorthy:2025fnu, Rizaldy:2026cln}. Among the most promising approaches is Stern--Gerlach interferometry (SGI) employing nanodiamonds containing nitrogen-vacancy (NV) centers, where spin-dependent magnetic forces coherently separate and recombine the center-of-mass wave packets~\cite{Scala:2013matter, Yin:2013lqs, Pedernales:2019motionaldynamical, Marshman:2021constructing, Zhou:2022catapulting, Zhou:2022yvj, Zhou:2024spin, Rizaldy:2026cln, Moorthy:2025fnu}. A particularly powerful development is incorporating transient inverted harmonic oscillator potentials, which exponentially amplify the spatial separation of the wave packets through a controlled inflationary stage~\cite{Romero-Isart:2017coherent, Pino:2016on-chip}. This mechanism conceptually resembles hilltop inflation in particle cosmology~\cite{Boubekeur:2005zm}; see also the review~\cite{Mazumdar:2010sa}. More recently, multistage inflationary protocols have been proposed within SGI to substantially enhance the achievable spatial separation while retaining the possibility of coherent recombination~\cite{Zhou:2024spin, Moorthy:2025fnu, Rizaldy:2026cln}.

Remarkably, these theoretical developments have identified protocols capable of generating spatial superpositions of order $\mathcal{O}(40)\,\mu\mathrm{m}$ for nanoparticles with masses of order $\mathcal{O}(10^{-15})\,\mathrm{kg}$, representing a significant advance toward experimentally viable quantum gravity-induced entanglement of masses (QGEM). Such superpositions offer a promising route to probing the quantum nature of gravity with massive objects in a tabletop laboratory. Nevertheless, an important challenge remains: to generate even larger spatial superpositions within shorter interferometric timescales while ensuring high-fidelity recombination and suppressing environmental decoherence. 

Our objective is to address this challenge by systematically optimising the multistage inflationary dynamics, magnetic-field configurations, and interferometer closure protocols. By simultaneously maximising spatial separation and minimising the time spent in decoherence-sensitive configurations, this approach aims to expand the experimentally accessible parameter space for QGEM and enable increasingly stringent tests of quantum coherence at macroscopic mass scales, which a single matter-wave interferometer can put to the litmus test.


Importantly, we introduce a novel Stern–Gerlach interferometry (SGI) scheme capable of generating spatial superpositions of order $\mathcal{O}(400)\,\mu\mathrm{m}$ using experimentally accessible magnetic-field parameters: a modest bias field of $0.01$–$0.1\,\mathrm{T}$, a field gradient of $\sim 5\times10^3\,\mathrm{T/m}$, and a field curvature of $\sim 5\times10^6\,\mathrm{T/m^2}$ along the superposition axis. The proposed scheme builds on our previously developed magnetic chip architectures~\cite{Elahi:2024diamagnetic-chip,Xiang:2026kwd}, offering a promising route to substantially larger spatial superpositions without requiring extreme magnetic fields.

\begin{itemize}
\item 
{\bf Enhanced spatial superposition using a double-well potential}: An alternative approach to amplifying spatial superpositions employs a double-well or Mexican-hat potential~\cite{Roda-Llordes:2023mqs}. We will show that incorporating this Mexican-hat potential into SGI offers a promising route to achieving larger wave-packet separations. In previous studies \cite{Zhou:2024spin, braccini2024exponential}, the Mexican-hat potential was also employed, but the focus was primarily on its inverted harmonic region, which was used to increase the spatial superposition size. In this study, we aim to exploit the Mexican-hat potential more fully, such that the expansion of the spatial superposition is not restricted to its inverted harmonic region but can extend to the maximum separation achievable within the potential. This approach is expected to allow us to achieve a larger spatial superposition size than those reported in previous studies.

\item
    {\bf Three-stage interferometry and faster recombination}: The double-well potential also facilitates both wave-packet separation and subsequent recombination, potentially enabling a more efficient three-stage SGI protocol with shorter interferometer closure times. Such potentials can be engineered using nonlinear magnetic fields~\cite{Rizaldy:2026cln,Moorthy:2025}, providing a practical route to larger spatial superpositions while reducing exposure to environmental decoherence.

\item {\bf Less stringent constraints on nonlinear magnetic-field fluctuations}: The three stage setup is far superior not only from the perspective of creating larger spatial superposition in a shorter time span but also, it requires less stringent criteria on the magnetic field fluctuations to create and maintain spatial superposition for a recombination and contrast.  As we will show that the wave packets in the SGI can still achieve approximately $99\%$ contrast if the  magnetic-field gradient fluctuations is below $\delta \eta_{nl}/\eta_{nl}<10^{-9}$ for the nonlinear magnetic-field gradient and $\delta \eta_l/\eta_l<10^{-7}$ for the linear magnetic-field gradient. The threshold for the nonlinear magnetic-field gradient fluctuations is 3–4 orders of magnitude more stringent than that in the five-stage SGI setup (see \cite{Rizaldy:2026cln,Moorthy:2025}). We believe this is due to the fewer stages of SGI we require in this case.
    
\end{itemize}

The paper is organised as follows. In Section \ref{Sec2}, we introduce the Hamiltonian of a nanodiamond particle with an NV center in two dimensions. This section also describes the magnetic-field configurations considered in this work. We consider two magnetic-field configurations, each of which can trap the nanodiamond particle in either a harmonic potential or a double-well potential. Section \ref{Sec3} describes these two potentials. The equations of motion of the nanodiamond particle for each potential are discussed in Section \ref{Sec4}. Next, Section \ ref {Sec5} presents the SGI protocol used in this work. Section \ ref {Sec6} presents the numerical results for the resulting spatial separation. Before discussing the interference contrast in Section \ref{Sec8}, we first present the wave functions of the nanodiamond particle in each potential in Section \ref{Sec7}. Finally, Section \ref{Sec9} presents the conclusions. The paper also includes one appendix, which is presented in Appendix \ref{ApenA}.


\section{Hamiltonian}\label{Sec2}

\begin{figure*}[htbp]
    \centering
    \begin{subfigure}[t]{0.68\textwidth}
        \centering
        \includegraphics[width=\linewidth]{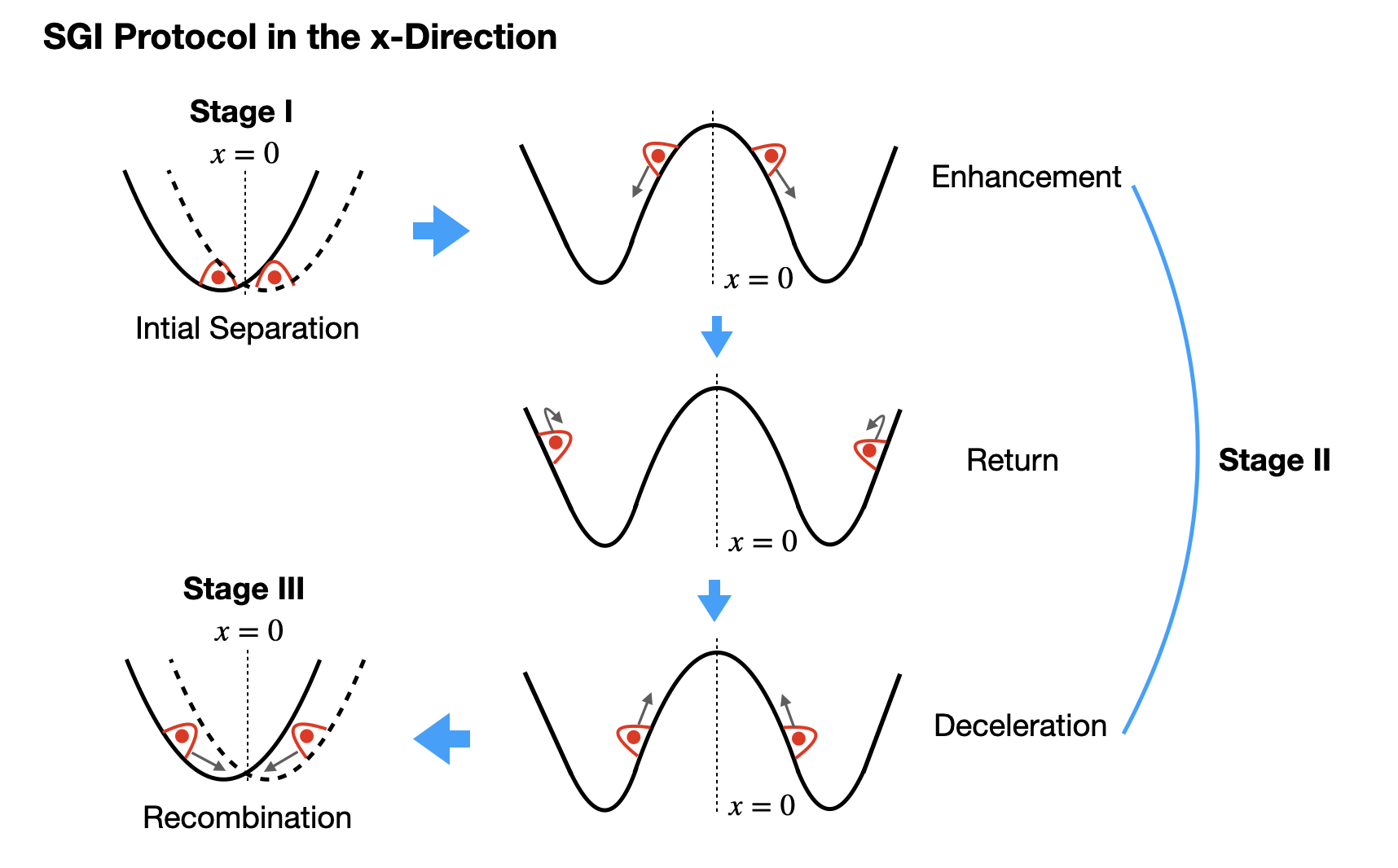}
        \caption{}
        \label{fig:3a}
    \end{subfigure}
    \hspace{0.15cm}
    \begin{subfigure}[t]{0.3\textwidth}
        \centering
        \includegraphics[width=\linewidth]{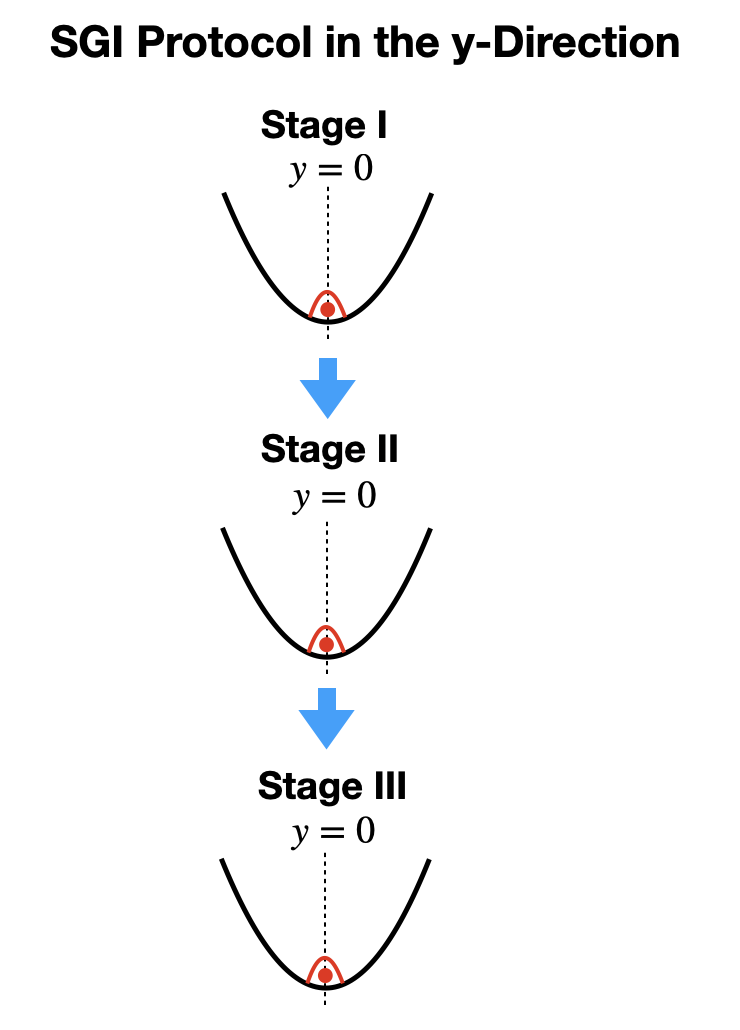}
        \caption{}
        \label{fig:3b}
    \end{subfigure}

\caption{\small Illustration of the SGI protocol used in this study. Panel (a) shows the SGI protocol along the $x$-direction, while panel (b) shows the protocol along the $y$-direction. The protocol consists of three stages. A spatial superposition is formed along the $x$-direction, with two possible trajectories determined by the spin states, namely $\ket{+1}\to\ket{0}\to\ket{+1}$ and $\ket{-1}\to\ket{0}\to\ket{-1}$. Along the $y$-direction, the nanodiamond particle remains at $y=0$ throughout the SGI protocol.}
\label{fig:3}
\end{figure*}

Before introducing the Stern–Gerlach Interferometry (SGI) protocol used in this work, we first present the Hamiltonian of a nanodiamond embedded with a nitrogen-vacancy (NV) center in the presence of a two-dimensional external magnetic field $\hat{\boldsymbol{B}}$. Mathematically, the Hamiltonian can be written as \cite{Pedernales:2019motionaldynamical, Marshman:2019sne}
\begin{eqnarray}\label{eq:1}
\hat{\boldsymbol{H}}&=&\frac{\hat{P}^2_x}{2m}+\frac{\hat{P}^2_y}{2m}-\frac{\chi_{\rho}\,m}{2\mu_0}\,\hat{\boldsymbol{B}}^2+\mu\,(\hat{\boldsymbol{S}}.\hat{\boldsymbol{B}})+\hbar D \hat{S}^2_z\nonumber\\
&\,\,&+\frac{m}{2}\,\omega^2_x\,\hat{x}^2+\frac{m}{2}\,\omega^2_y\,\hat{y}^2.
\end{eqnarray}
The first and second terms correspond to the kinetic energy of the nanodiamond along the $x$- and $y$-directions, respectively. The third and fourth terms describe the interaction between the nanodiamond and the external magnetic field. In particular, the third term,  $\frac{-\chi_{\rho}\,m}{2\mu_0}\,\hat{\boldsymbol{B}}^2$, accounts for the diamagnetic energy of the nanodiamond, with a mass susceptibility of $\chi_{\rho}=-6.2\times10^{-9}\,\mathrm{m^3/kg}$. Meanwhile, the fourth term, $\mu\,(\hat{\boldsymbol{S}}.\boldsymbol{B})$, describes the Zeeman interaction between the NV center spin and the external magnetic field, where $\mu=h\,\times\,2.8\,\times\,10^{10}\,\,\mathrm{Hz/T}$. The fifth term describes the zero-field splitting of the NV center. The NV center has a ground state with total spin $S=1$, consisting of three spin states, namely $\ket{+1}$, $\ket{0}$, and $\ket{-1}$ \footnote{In this study, the states $\ket{\pm 1}$ are eigenstates of the spin operator along the $x$-direction ($\hat{S}_x$), with corresponding eigenvalues of $\pm 1$. We assume that the NV axis is aligned with the $x$-direction, so that rotational dynamics arising from misalignment between the NV axis and the magnetic field can be neglected.}. The zero-field splitting lifts the energy degeneracy between the $\ket{0}$ and $\ket{\pm1}$ states, with $D=2\pi\times2.8\,\mathrm{GHz}$. The last two terms correspond to the harmonic trapping potentials along the $x$ and $ y$ directions. The trapping frequencies are chosen as $\omega_x=2\pi\times0.01\,\mathrm{Hz}$ and $\omega_y=2\pi\times521\,\mathrm{Hz}$, ensuring that spatial superposition occurs only along the $x$-direction, while the $ y$-direction is well trapped for the nanodiamond with the help of a diamagnetic trap, as constructed in refs. \cite{Elahi:2024diamagnetic-chip, Xiang:2026kwd}.  In fact, we will obtain $\omega_x$ using the linear and nonlinear magnetic field sequences, which we describe below. However, as mentioned above, we need $\omega_y$ to be large so the particle remains trapped in that direction. 
Throughout this work, we assume that the nanodiamond's rotational angular momentum is negligible following the works of \cite{Xiang:2026kwd}. However, as we have shown before that a finite rotation of the nanodiamond along the NV axis will not change the superposition size, see~\cite{Zhou:2024pdl,Rizaldy:2024viw}~
\footnote{Rotation along the NV axis helps to gyroscopically stabilise the nanodiamonds during spatial superposition in the inhomogeneous magnetic field.~\cite{Zhou:2024pdl,Rizaldy:2024viw},
see~\cite{Stickler:2018probing,stickler2021quantum,ma2021torque,Rusconi:2022jhm}. Otherwise, We would need the NV to be sufficiently close to the moment of inertia, as first suggested in \cite{Japha:2022}. }

This study uses two types of external magnetic fields: linear and nonlinear. We switch these magnetic fields on and off during the SGI protocol. 
\begin{itemize}

\item The linear external magnetic field is given by \cite{Marshman:2021constructing,Rizaldy:2026cln}
\begin{eqnarray}\label{eq:2}
\boldsymbol{B}_{l}(x,y)=\left[B_{0(l)}+\eta_l\,(x+c_l)\right]\,\hat{\boldsymbol{e}}_x-\eta_l\,y\,\hat{\boldsymbol{e}}_y.
\end{eqnarray}
Here, $B_{0(l)}$ denotes the linear bias magnetic field along the $x$-direction, with units of $\mathrm{T}$, while $\eta_l$ denotes the gradient of the linear magnetic field, with units of $\mathrm{T/m}$, and $c_l$ is a constant shift in the position of the magnetic field, required to make the superposition symmetric. This constant shift ensures that the potential-energy minimum along the $x$-axis is at $x=0$ when the nanodiamond is in the spin state $\ket{0}$. This adjustment is necessary because the linear bias magnetic field $B_{0(l)}$ can shift the potential-energy minimum away from $x=0$. Therefore, we choose
 \begin{eqnarray}\label{eq:5}
       c_l=\frac{\chi_{\rho}\,\eta_l}{\mu_0}\,\left(\frac{B_{0(l)}}{\left(\omega^2_l+\omega^2_x\right)}\right),
 \end{eqnarray}
We obtain this expression by differentiating the potential energy Eq. (\ref{eq:6}) with respect to $x$ and setting the minimum position to zero. The bias magnetic field aligns the NV spin along the $x$-direction, also required to suppress the Majorana spin flip~\cite{Marshman_2020}.

\item The nonlinear magnetic field used in this study is expressed as follows \cite{Zhou:2024spin}
\begin{eqnarray}\label{eq:3}
\boldsymbol{B}_{nl}(x,y)&=&\left[B_{0(nl)}-\eta_{nl}\,\left(x^2-y^2\right)\right]\,\hat{\boldsymbol{e}}_x\nonumber\\
&\,\,&-2\eta_{nl}\,x\,y\,\hat{\boldsymbol{e}}_y.
\end{eqnarray}
where $B_{0(nl)}$ denotes the nonlinear magnetic bias field along the $x$-direction, with units of $\mathrm{T}$, while $\eta_{nl}$ represents the gradient of the nonlinear magnetic field, with units of $\mathrm{T/m^2}$. 
\end{itemize}

During the SGI protocol, the magnetic field is switched on and off following this sequence
\begin{equation}
\boldsymbol{B}(x,y) =
\begin{cases}
\boldsymbol{B}_l(x,y), & \text{for } t \leq t_1, \\[4pt]
\boldsymbol{B}_{nl}(x,y), & \text{for } t_1 < t \leq t_2, \\[4pt]
\boldsymbol{B}_l(x,y), & \text{for } t_2 < t \leq t_3,
\end{cases}
\end{equation}
Here, $t_1$, $t_2$, and $t_3$ denote the durations of the first, second, and third stages, respectively. Section \ref{Sec5} describes these stages in detail. In principle, smooth switching functions can describe the switching process to provide a more realistic model \cite{Marshman:2019sne}. However, we assume the switching process occurs rapidly enough that its duration can be neglected. Therefore, we approximate the switching between the linear and nonlinear magnetic-field configurations as instantaneous and represent it with a step function. The next section discusses the potential profiles corresponding to each external magnetic-field configuration.

\section{Potential Profiles}\label{Sec3}

\begin{figure}[htbp]
    \centering
    \begin{subfigure}{0.5\textwidth}
        \centering
        \includegraphics[width=\textwidth]{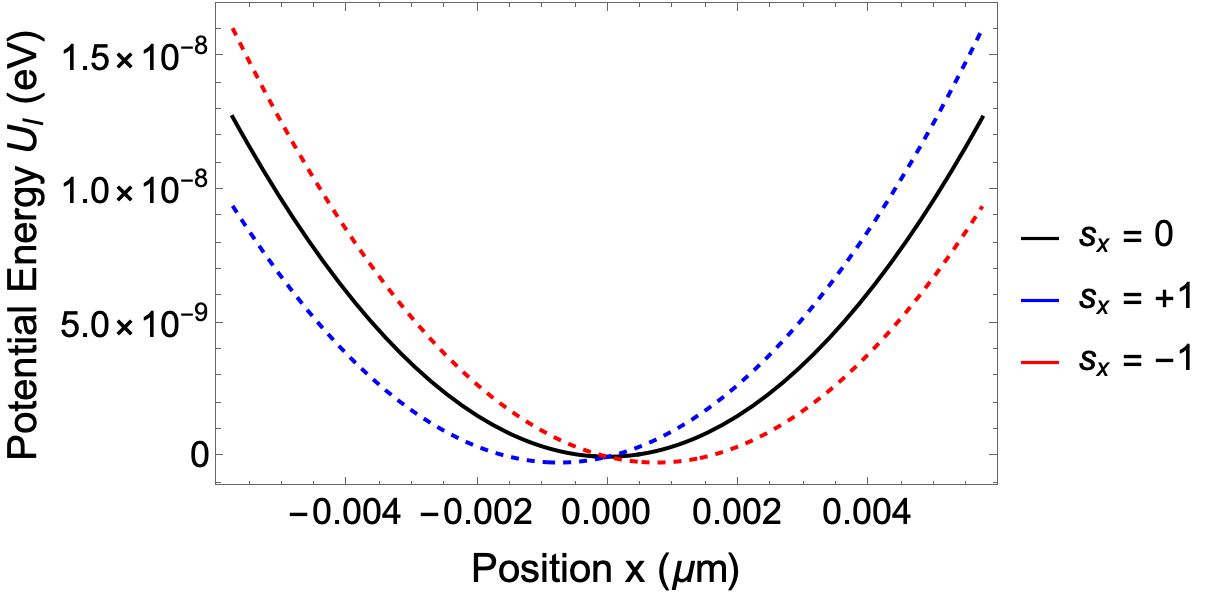}
        \caption{}
        \label{fig:1a}
    \end{subfigure}
    \hfill
    \begin{subfigure}{0.42\textwidth}
        \centering
        \includegraphics[width=\textwidth]{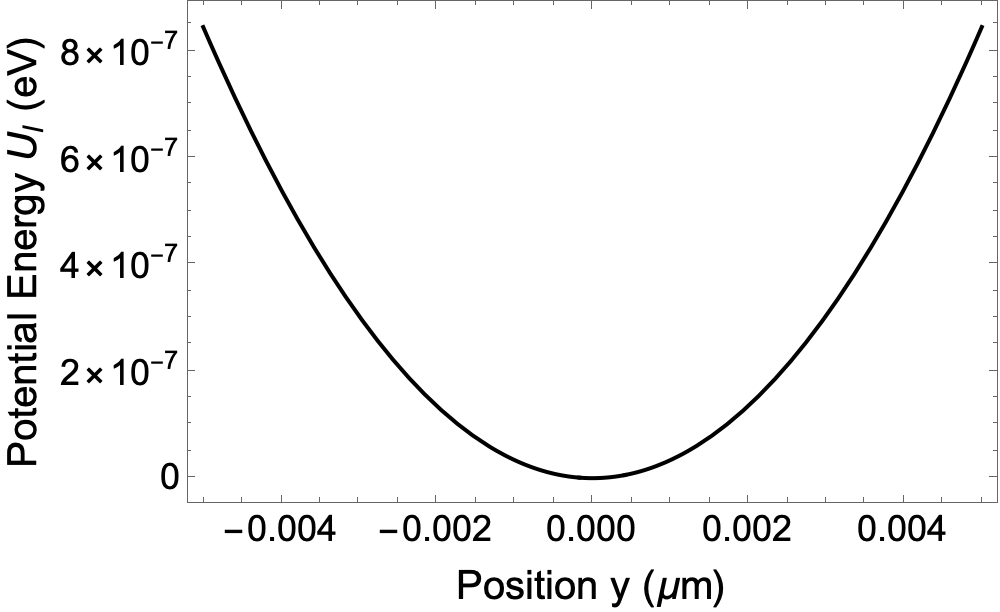}
        \caption{}
        \label{fig:1b}
    \end{subfigure}
    
    \caption{\small  Plot of the potential energy of the nanodiamond in the presence of a linear external magnetic field as a function of the particle position. The black, blue, and red curves correspond to $s_x=0$, $s_x=+1$, and $s_x=-1$, respectively. Panel (a) shows the potential along the $x$ direction $(y=0)$, where the trapping frequency is set to $\omega_x=2\pi\times0.001\,\mathrm{Hz}$, such that $\omega_l\gg\omega_x$ Here $\omega_{l}=2\pi \times 55.8\,\mathrm{Hz}$ (see Table \ref{tab:1b}). Meanwhile panel (b) shows the potential along the $y$ direction $(x=0)$, where the trapping frequency is set to $\omega_y=2\pi\times521\,\mathrm{Hz}$, so that $\omega_y\gg\omega_l$. We choose these trapping frequencies to ensure that, in the $y$-direction, the nanodiamond remains confined in a high-frequency harmonic potential, so spatial superposition occurs only along the $x$-direction. Here, $m=10^{-15}\,\mathrm{kg}$, $B_{0(l)}=0.001\,\mathrm{T}$ and $\eta_l=5000\,\mathrm{T/m}$ are used.}
    \label{fig:1}
\end{figure}

In this section, we discuss the potential energy profiles of the nanodiamond under linear and nonlinear magnetic fields. For the linear magnetic field given by Eq. (\ref{eq:2}), the potential energy is
\begin{eqnarray}\label{eq:6}
U_l (x,y)&=&\frac{m}{2}\,\,\left(\omega^2_l+\omega^2_x\right)\,(x+c_l)^2+\frac{m}{2}\,\,\left(\omega^2_l+\omega^2_y\right)\,y^2\nonumber\\
&\,\,&+\left(\left(\frac{-\chi_{\rho}\,m\,\eta_l}{\mu_0}\right)\,B_{0(l)}+\mu\,\eta_l\,s_x\right)(x+c_l)\nonumber\\
&\,\,&+\left(\frac{-\chi_{\rho}\,m}{2\,\mu_0}\right)\,\,B^2_{0(l)}+\mu\,s_x\,B_{0(l)},
\end{eqnarray}
where 
\begin{equation}
\omega^2_l=\frac{-\chi_{\rho}\,\eta_l^2}{\mu_0}.
\end{equation}
Table \ref{tab:1b} gives the value of 
$ \omega_l$ for specific values of $\eta_l$ required for creating the superposition in our setup.Table \ref{tab:1a} gives the values of $B_0,~\eta_{l}$. See also the caption of 
Fig.~\ref{fig:1}.

We obtain the linear potential energy by substituting the linear magnetic field into the Hamiltonian Eq.~(\ref{eq:1}). Here, the spin operator is represented by its eigenvalues $s_x=\{+1,0,-1\}$. When the linear magnetic field is switched on, the nanodiamond is trapped in a harmonic potential along both the $x$ and $ y$ directions, as shown in Fig. \ref{fig:1}. In particular, based on Fig. \ref{fig:1a}, for $s_x=0$, the potential energy has its minimum point precisely at $x=0$. This minimum point shifts slightly to the left when the spin eigenvalue changes to $s_x=+1$ and to the right when it changes to $s_x=-1$. This means that if the nanodiamond is prepared in a spin superposition state of $\ket{+1}$ and $\ket{-1}$, it generates a small spatial superposition (approximately $\sim 0.1-0.2\,\,\mathrm{\mu m}$ for a nanodiamond with $m=10^{-17}\,\mathrm{kg}$ and $\eta_l=5000\,\mathrm{T/m}$, see \cite{Rizaldy:2026cln}). Thus, in this SGI protocol, the harmonic potential helps generate a small spatial superposition.

\begin{figure}[htbp]
    \centering
    \begin{subfigure}{0.42\textwidth}
        \centering
        \includegraphics[width=\textwidth]{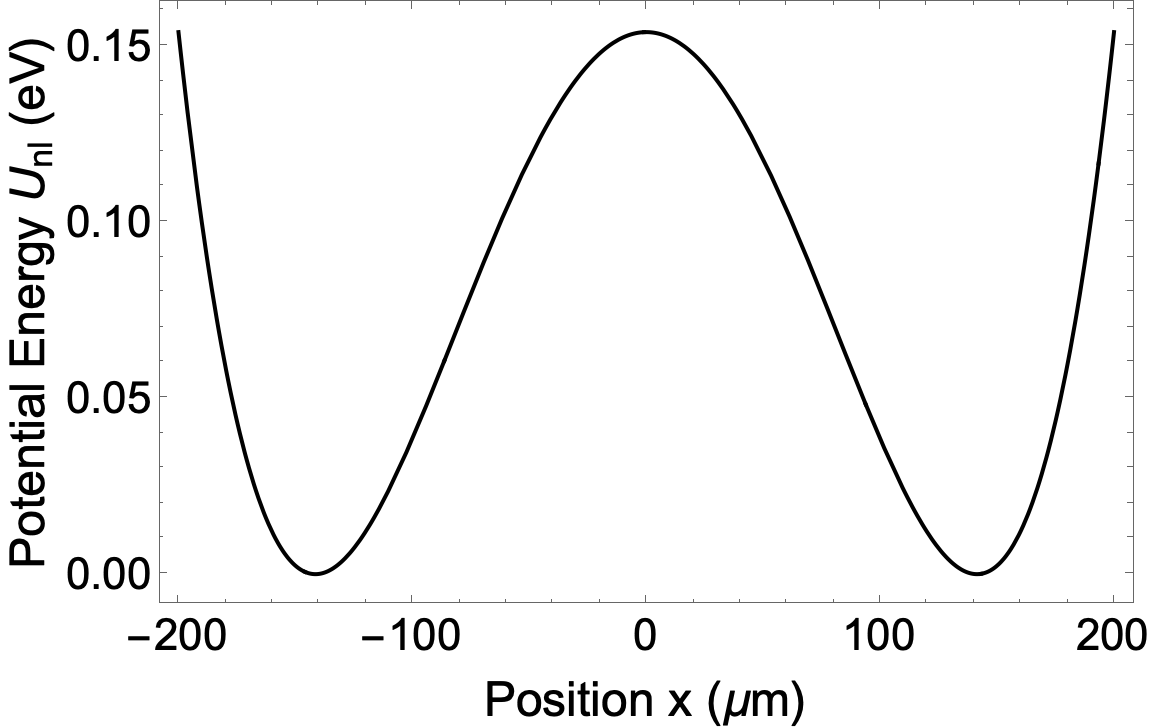}
        \caption{}
        \label{fig:2a}
    \end{subfigure}
    \hfill
    \begin{subfigure}{0.42\textwidth}
        \centering
        \includegraphics[width=\textwidth]{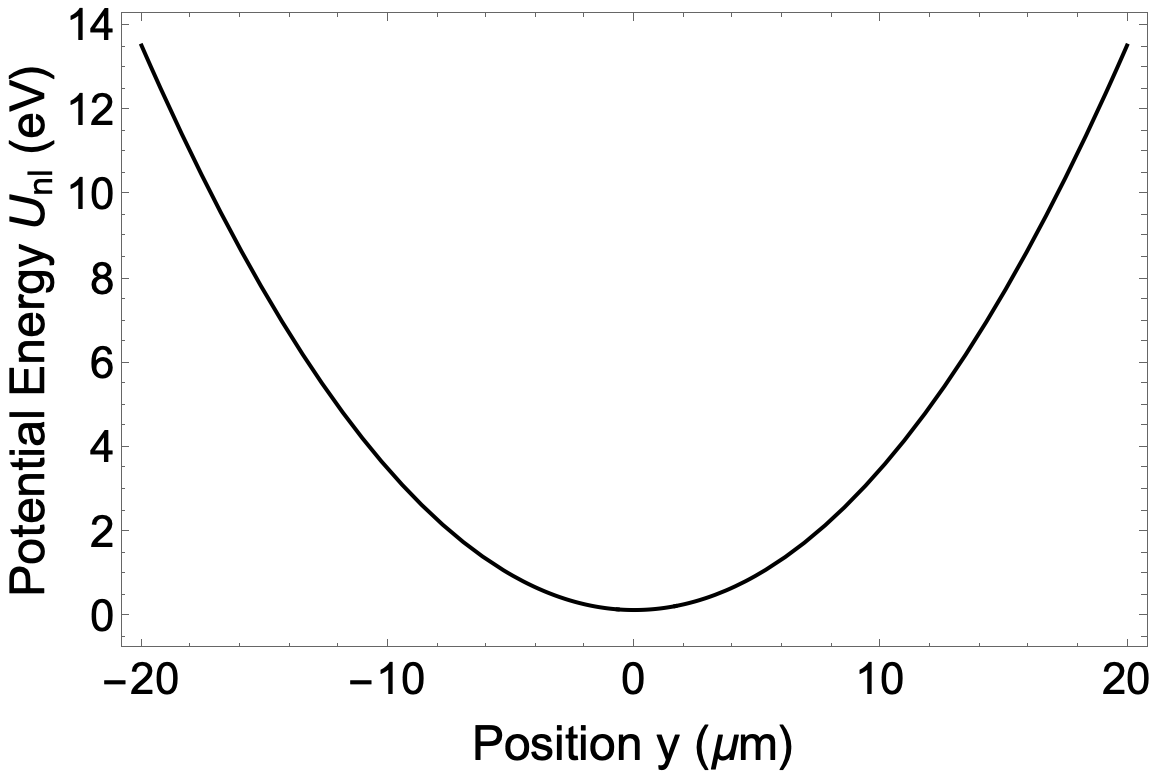}
        \caption{}
        \label{fig:2b}
    \end{subfigure}
    
    \caption{\small  Plot of the potential energy of the nanodiamond in the presence of a nonlinear external magnetic field as a function of the particle position for $s_x=0$. Panel (a) shows the potential along the $x$ direction $(y=0)$ , where the trapping frequency is set to $\omega_x=2\pi\times0.001\,\mathrm{Hz}$, such that $\omega_{nl}\gg\omega_x$. Here $\omega_{nl}=2\pi \times 11.2\,\mathrm{Hz}$ (see Table \ref{tab:1b}). Panel (b) shows the potential along the $y$ direction $(x=0)$. Where the trapping frequency is set to $\omega_y=2\pi\times521\,\mathrm{Hz}$, ensuring that $\omega_y\gg\omega_{nl}$. We select the trapping frequencies to keep the nanodiamond confined in a high-frequency harmonic potential along the $y$-direction, restricting spatial superposition to the $x$-direction. Here,  $m=10^{-15}\,\mathrm{kg}$, $B_{0(nl)}=0.1\,\mathrm{T}$ and $\eta_{nl}=5\times10^6\,\mathrm{T/m^2}$ are used.}
    \label{fig:2}
\end{figure}

For the nonlinear magnetic field, the potential energy is given by
 \begin{eqnarray}\label{eq:7}
U_{nl}(x,y)&=&-\frac{m}{2}\,\left(\omega^2_{nl}-\omega^2_x\right)\,x^2+\frac{m}{2}\,\left(\omega^2_{nl}+\omega^2_y\right)\,y^2\nonumber\\
&\,\,&+\frac{m}{2}\,\kappa^2_{nl}\,\left(x^4+y^4+2\,x^2\,y^2\right)\nonumber\\
&\,\,&+\left(\frac{-\chi_{\rho}\,m}{2\mu_0}\right)\,B^2_{0(nl)},
\label{pot-0}
\end{eqnarray}
where 
\begin{equation}\label{omeganl}
\omega^2_{nl}=\frac{-2\,\chi_{\rho}\,\eta_{nl}\,B_{0(nl)}}{\mu_0}.
\end{equation}
and 
\begin{equation}\label{kappanl}
\kappa^2_{nl}=\frac{-\chi_{\rho}\,\eta^2_{nl}}{\mu_0}. 
\end{equation}
See Tables~\ref {tab:1} and \ref{tab:1b} for the values we used in this paper.

We obtained this potential energy by substituting the nonlinear magnetic field into the Hamiltonian (\ref{eq:1}). Here, we consider $s_x=0$, since the nanodiamond is in the spin state $\ket{0}$ when the linear magnetic field is switched on. Here, we map the electronic spin onto a nearby nuclear spin, which is technologically possible and can enhance the spin coherence of the NV spin; see Ref.~\cite{Abobeih2018}.

Fig. \ref {fig:2} shows the potential energy as a function of position along the $x$- and $y$-directions. Unlike the linear magnetic field, the nonlinear magnetic field produces a Mexican-hat or double-well potential along the $x$-direction (see Fig. \ref{fig:2a}), whereas the potential along the $y$-direction remains harmonic (see Fig. \ref{fig:2b}). In this study, the Mexican-hat potential plays an important role because it can enhance the small spatial superposition generated by the linear magnetic field and subsequently bring the nanodiamond back to its original position. Section \ref{Sec5} explains this potential's role in the SGI protocol in more detail.

\section{Equations of Motion for Each Magnetic Field Configuration}\label{Sec4}
In this section, we present the centre-of-mass (CoM) equations of motion for the nanodiamond particle under each magnetic-field configuration. We restrict the discussion to the equation of motion along the $x$-direction. Along the $y$-direction, the nanodiamond remains trapped in a harmonic potential centred at $y=0$ throughout the protocol. This requires cooling the nanodiamond CoM in the $y$ direction as part of the initial conditions. This is because both the linear and nonlinear magnetic fields generate a high-frequency harmonic potential along the $y$-direction (see Figs. \ref{fig:1b} and \ref{fig:2b}). Therefore, if the nanodiamond particle is initially located at $y=0$, it will remain at this position throughout the SGI protocol.\footnote{Meanwhile, the $z$-direction corresponds to the direction along which the nanodiamond particle is levitated. This levitation is intended to reduce the influence of Earth's gravitational field on the particle \cite{Elahi:2024diamagnetic-chip}.} The illustration of the nanodiamond particle's position along the $y$-direction is shown in Fig. \ref{fig:3b}. This section is divided into two parts according to the external magnetic-field configuration.

\subsection{Linear Magnetic Field}
The equation of motion of the nanodiamond particle along the $x$-direction when the linear magnetic field is applied  can be obtain by considering its Hamiltonian. Substituting the Eq. (\ref{eq:2}) into the Hamiltonian equation
\begin{eqnarray}
\hat{\boldsymbol{H}}_l&=&\frac{\hat{P}^2_x}{2\,m}+\frac{\hat{P}^2_y}{2\,m}+\frac{m}{2}\,\Big(\omega^2_l+\omega^2_x\Big)\,(\hat{x}+c_l)^2\nonumber\\
&\,\,&+\frac{m}{2}\,\Big(\omega^2_l+\omega^2_y\Big)\,\hat{y}^2+\left(\frac{-\chi_{\rho}\,m}{\mu_0}\right)\,B^2_{0(l)}+\mu\,B_{0(l)}\,\hat{S}_x\nonumber\\
&\,\,&+\left(\left(\frac{-\chi_{\rho}\,m\,\eta_l}{\mu_0}\right)\,B_{0(l)}+\mu\,\eta_l\hat{S}_x\right)\,(\hat{x}+c_l)
\end{eqnarray}
The equations of motion are then obtained using the Heisenberg equation, yielding
\begin{eqnarray}\label{eq:12}
\frac{d^2\braket{\hat{x}}_l}{dt^2}&=&\frac{i}{m\hbar}\,\,\left<\left[\hat{\boldsymbol{H}}_l,\hat{P}_x\right]\right>\nonumber\\
&=&-\left(\omega^2_l+\omega^2_x\right)\,\braket{\hat{x}}_l-\frac{\mu\,\eta_l}{m}\,s_x,
\end{eqnarray}
where $s_x\equiv\braket{\hat{S}_x}={-1,0,+1}$. The equation of motion of the nanodiamond particle under the linear magnetic field takes the form of a harmonic oscillator, whose behaviour depends on the spin eigenvalue ($s_x$). Consequently, the solution also depends on the nanodiamond's spin state. If the nanodiamond is prepared in a spin superposition state, this can generate a spatial superposition, as explained in Section \ref{Sec3}. The oscillation frequency is dominated by $\omega_l$, since we choose $\omega_l\gg\omega_x$. Table \ref{tab:1b} gives the value of $ \omega_l$.

\subsection{Non-Linear Magnetic Field}
For the nonlinear magnetic field, we substitute Eq. (\ref{eq:5}) into the Hamiltonian in equation (\ref{eq:1}), yielding
\begin{eqnarray}
\hat{\boldsymbol{H}}_{nl}&=&\frac{\hat{P}^2_x}{2\,m}+\frac{\hat{P}^2_y}{2\,m}-\frac{m}{2}\,\left(\omega^2_{nl}-\omega^2_x\right)\,x^2\nonumber\\
&\,\,&+\frac{m}{2}\,\left(\omega^2_{nl}+\omega^2_y\right)\,y^2+\left(\frac{-\chi_{\rho}\,m}{2\mu_0}\right)\,B^2_{0(nl)}\nonumber\\
&\,\,&+\frac{m}{2}\,\kappa^2_{nl}\,\left(x^4+y^4+2\,x^2\,y^2\right).
\end{eqnarray}
As in the linear magnetic field case, we obtain the equations of motion using the Heisenberg equation. For the spin state corresponding to $s_x=0$ (since the nanodiamond is in the spin state $\ket{0}$ when the nonlinear magnetic field is switched on). During this phase, we map the electronic spin into the nuclear spin following ~\cite{Abobeih2018}. The equation of motion along the $x$-direction is given by
\begin{eqnarray}\label{eq:10}
\frac{d^2\braket{\hat{x}}_{nl}}{dt^2}&=&\frac{i}{m\hbar}\,\,\left<\left[\hat{\boldsymbol{H}}_{nl},\hat{P}_x\right]\right>\nonumber\\
&=&\left(\omega^2_{nl}-\omega^2_x\right)\,\braket{\hat{x}}_{nl}-2\,\kappa^2_{nl}\,\Big(\braket{\hat{x}^3}_{nl}+\braket{\hat{x}\hat{y}}^2\Big)\nonumber\\
&\simeq&\left(\omega^2_{nl}-\omega^2_x\right)\,\braket{\hat{x}}_{nl}-2\,\kappa^2_{nl}\,\braket{\hat{x}^3}_{nl},
\end{eqnarray}
Since the motion in the $y$-direction remains centered around y=0 throughout the protocol, we assume that the mixed contribution $\langle \hat{x}\hat{y}^{2}\rangle$ is negligible and therefore omit this term from the equation of motion. This will be particularly true if we can experimentally obtain very good motional cooling in the $y$ direction. Since the particle is well trapped in the $y$ direction with $\omega_y\gg \omega_{nl}$, we can neglect this cross-term.

We further approximate the third moment by the cube of the mean position, $\langle \hat{x}^{3}\rangle \simeq \langle \hat{x}\rangle^{3}$, thereby neglecting the contribution from fluctuations around the mean position. Under these approximations, the equation of motion becomes
\begin{equation}\label{eq:x}
\frac{d^2\braket{\hat{x}}_{nl}}{dt^2}\simeq\left(\omega^2_{nl}-\omega^2_x\right)\,\braket{\hat{x}}_{nl}-2\,\kappa^2_{nl}\,\braket{\hat{x}}^3_{nl}.
\end{equation}
This equation describes the motion of the nanodiamond trapped in a Mexican-hat potential. The values of $\omega_{nl}$ and $\kappa_{nl}$ are given in Table \ref{tab:1b}.

\section{Stern–Gerlach Interferometry Protocol}\label{Sec5}

The SGI protocol considered in this study follows the schematic illustration shown in Fig. \ref{fig:3}. The protocol has three stages. Throughout the protocol, the linear ($\boldsymbol{B}_l(x,y)$) and nonlinear ($\boldsymbol{B}_{nl}(x,y)$) magnetic fields are applied according to the sequence given in Eq. (\ref{eq:5}). Before the protocol begins, the nanodiamond particle is prepared in a spin superposition state of $\ket{+1}$ and $\ket{-1}$, with initial positions $x_0=0$ and $y_0=0$ and zero initial velocity. The SGI protocol then proceeds through the following three stages.

\begin{itemize}
\item  \textbf{Stage I}: At this stage, the linear magnetic field is switched on, causing the nanodiamond particle to experience a harmonic potential along both the $x$ and $ y$ directions. Since the initial state of the nanodiamond particle is a spin superposition of $\ket{+1}$ and $\ket{-1}$, the wave packet corresponding to the spin state $\ket{+1}$ moves to the left, while the wave packet corresponding to $\ket{-1}$ moves to the right. Consequently, the two wave packets develop a small spatial separation along the $x$-direction. To enhance this separation, the Mexican-hat potential is applied in the next stage. Meanwhile, along the $y$-direction, the nanodiamond particle remains at $y=0$ throughout this stage.

\item \textbf{Stage II}: After a small spatial superposition is formed in Stage I, the linear magnetic field is switched off and the nonlinear magnetic field is switched on. A $\pi/2$ pulse is also applied to transform the spin superposition state of $\ket{+1}$ and $\ket{-1}$ into $\ket{0}$. As a result, the potential along the $x$-direction changes into a Mexican-hat potential, while the potential along the $y$-direction remains harmonic. Because the potential along the $x$-direction now takes the form of a Mexican-hat potential, the small spatial separation generated in Stage I increases until it reaches its maximum. At this point, the maximum separation is reached. Subsequently, the separation decreases, bringing the nanodiamond back to nearly its original position by the end of Stage II. Meanwhile, along the $y$-direction, the potential remains harmonic, keeping the nanodiamond at $y=0$ throughout this stage.

\item \textbf{Stage III}: As both wave packets approach $x=0$, the nonlinear magnetic field is switched off, and a $\pi/2$ pulse is applied, returning the spin state of the nanodiamond particle to a superposition of $\ket{+1}$ and $\ket{-1}$. Subsequently, the linear magnetic field is switched on again, restoring the harmonic potential along both the $x$ and $y$ directions. At this stage, the spatial separation generated during Stage I is recombined. Along the $y$-direction, the nanodiamond particle remains at $y=0$ throughout this stage.
\end{itemize}
This sequence is designed to achieve a large spatial superposition along the $x$-direction within a short time (approximately 0.3 s) and to ensure the recombination of the centre of mass (CoM) at the end of the protocol. Along the $y$-direction, no spatial superposition occurs because the nanodiamond remains at $y=0$ throughout all three stages. In the next section, we present the numerical results for the spatial superposition size generated by this protocol.

\section{Superposition Size}\label{Sec6}

\begin{figure*}
\centering

\begin{subfigure}[t]{0.7\textwidth}
    \centering
    \includegraphics[width=\linewidth, height=5cm, keepaspectratio=false]{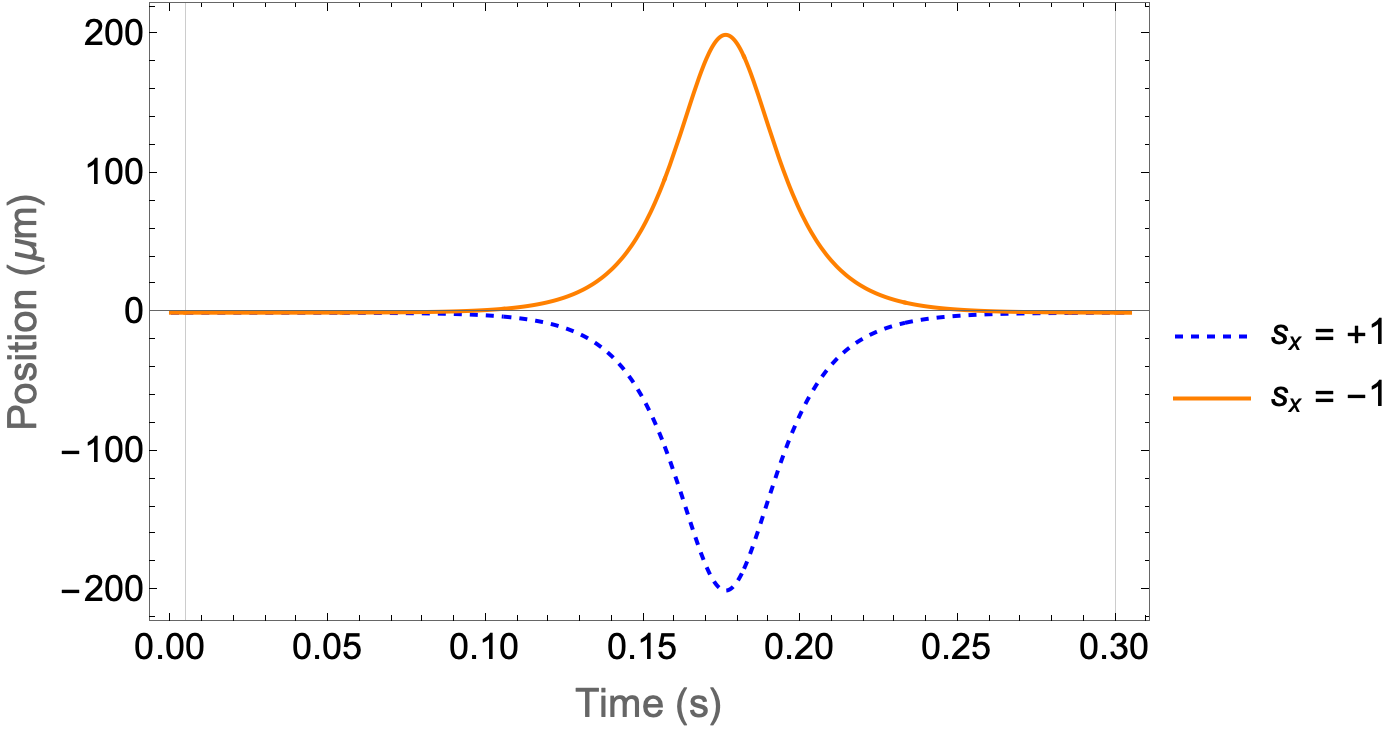}
    \caption{}
    \label{fig:4a}
\end{subfigure}

\vspace{0.3cm}

\begin{subfigure}[t]{0.4\textwidth}
    \centering
    \includegraphics[width=\linewidth]{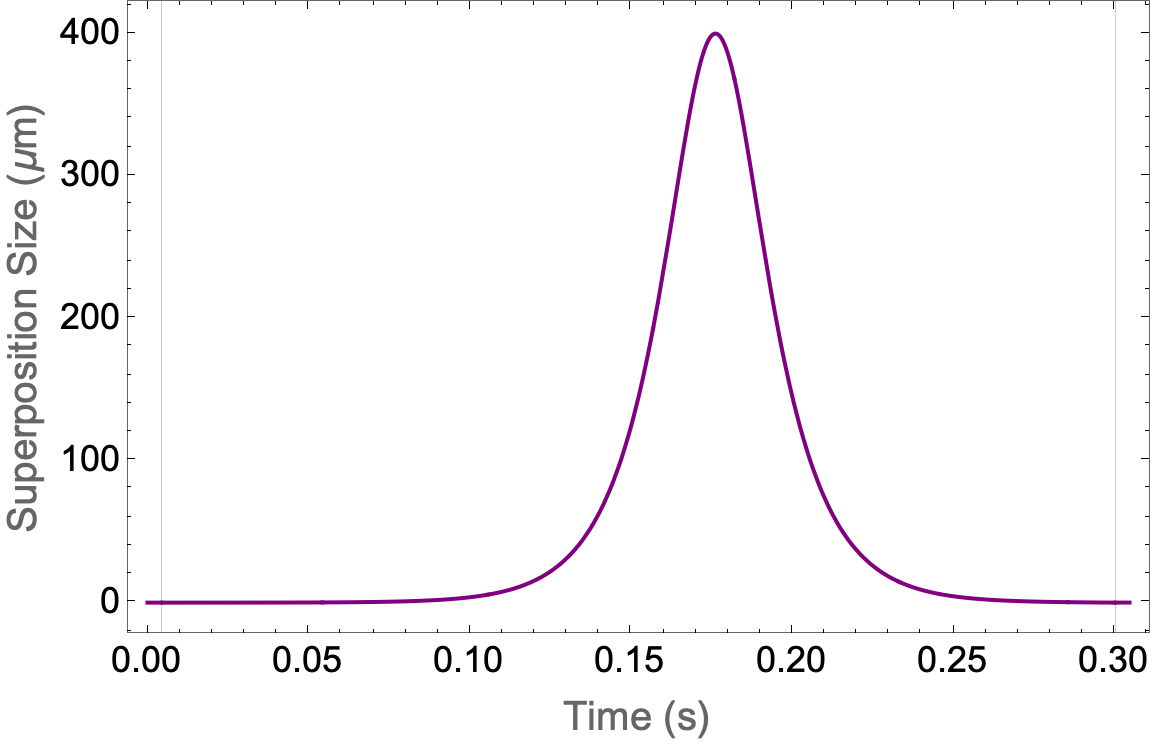}
    \caption{}
    \label{fig:4b}
\end{subfigure}
\hspace{0.02\textwidth}
\begin{subfigure}[t]{0.42\textwidth}
    \centering
    \includegraphics[width=\linewidth]{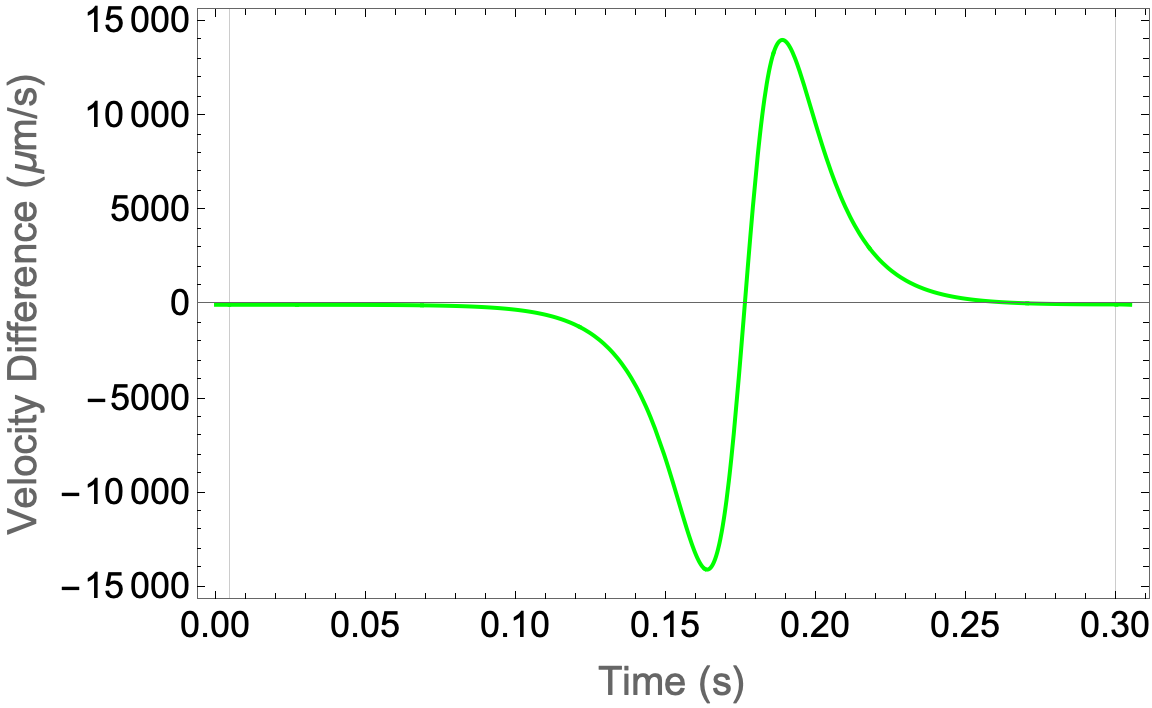}
    \caption{}
    \label{fig:4c}
\end{subfigure}
\caption{\small Numerical results for the SGI protocol with $m=10^{-15}\,\mathrm{kg}$. Panel (a) shows the particle positions along the $x$-direction as functions of time for the two possible trajectories. Panel (b) shows the superposition size as a function of time, while panel (c) shows the velocity difference between the two trajectories as a function of time. The numerical results show that the maximum superposition size reaches $400\,\mathrm{\mu m}$ at $t=0.176245\,\mathrm{s}$.}
\label{fig:4}
\end{figure*}

We calculate the superposition size during the SGI protocol numerically by solving the equations of motion for each stage. Section \ref{Sec4} gives the corresponding equations for each magnetic field configuration. Using the parameters in Table \ref{tab:1}, Fig. 
\ref {fig:4} plots the superposition size, particle positions and velocity difference between the two trajectories as functions of time.

\begin{table}[htbp]
\centering
\begin{subtable}{0.48\textwidth}
\centering
\begin{tabular}{ccccc}
\toprule
\multirow{2}{*}{\textbf{Stages}} & \multicolumn{4}{c}{\textbf{Parameters}} \\
\cmidrule(lr){2-5}
& $B_0$ (T) & $\eta_l$ (T/m) & $\eta_{nl}$ (T/m$^2$) & $t_{\rm stage}$ (s) \\
\midrule
1 & 0.001 & 5000 & -- & $0.00446$ \\
2 & 0.1 & -- & $5\times10^{6}$ & $0.2958$ \\
3 & 0.001 & 5000 & -- & $0.00446$ \\
\bottomrule
\end{tabular}
\caption{}
\label{tab:1a}
\end{subtable}
\par\medskip
\begin{subtable}{0.48\textwidth}
\centering
\begin{tabular}{cccc}
\toprule
\multirow{2}{*}{\textbf{Stages}} & \multicolumn{3}{c}{\textbf{Parameters}} \\
\cmidrule(lr){2-4}
& $\omega_l/2\pi$ (Hz) & $\omega_{nl}/2\pi$ (Hz) & $\kappa_{nl}/2 \pi$ (Hz/m)  \\
\midrule
1 & 55.8  & - & -\\
2 & - & 11.2 & 55\,896\\
3 & 55.8 & - & -\\
\bottomrule
\end{tabular}
\caption{}
\label{tab:1b}
\end{subtable}
\caption{Parameters used in the SGI protocol. Table (a) shows the parameters of the linear and nonlinear magnetic fields. These magnetic-field and gradient values are reasonable for a diamagnetic chip design; see \cite{Elahi:2024diamagnetic-chip, Xiang:2026kwd}. As shown in the papers above, currents within $10 {\rm \mu m}$ can create these gradients. Table (b) shows  $\omega_l$, $\omega_{nl}$, and $\kappa_{nl}$.}
\label{tab:1}
\end{table}

Fig. \ref{fig:4a} shows the nanodiamond's position during the SGI protocol. There are two trajectories in this figure, corresponding to the spin transitions $\ket{+1} \to \ket{0} \to \ket{+1}$ (blue curve) and $\ket{-1} \to \ket{0} \to \ket{-1}$ (orange curve). These two trajectories are symmetric. Both trajectories initially start at $x=0$ and begin to separate once the protocol starts. The trajectory corresponding to $s_x=+1$ moves in the negative $x$-direction, while the trajectory corresponding to $s_x=-1$ moves in the positive $x$-direction. A small spatial superposition first forms at $t=0.00446\,\mathrm{s}$, corresponding to the end of Stage I. Subsequently, during Stage II, the spatial separation increases, accompanied by an increase in the nanodiamond's velocity. This separation continues to increase until it reaches its maximum value of $400\,\mathrm{\mu m}$ at $t=0.176\,\mathrm{s}$ (see Fig. \ref{fig:4b}). At this point, the nanodiamond's velocity becomes zero (see Fig. \ref{fig:4b}). After reaching this maximum, the spatial separation begins to decrease. The nanodiamond subsequently decelerates, while the spatial separation continues to decrease until the end of Stage II. When the nanodiamond particle approaches $x=0$ at $t=0.30026\,\mathrm{s}$, the potential returns to a harmonic potential. Consequently, the two wave packets recombine at $x=0$ and $t=0.305\,\mathrm{s}$, marking the end of Stage III. These results show that incorporating the Mexican-hat potential into the SGI protocol can increase the maximum spatial superposition while also enabling wave-packet recombination within the protocol duration.

When we compare our results with those of previous studies \cite{Zhou:2024spin, braccini2024exponential}, we find a significant improvement in the spatial superposition size. As mentioned in the Introduction, this improvement arises because our protocol makes use of an aspect that was not fully exploited in previous studies. In our protocol, after the particle leaves the inverted harmonic region of the Mexican-hat potential, we allow it to continue moving away until it reaches its turning point, after which it naturally moves back. This approach allows us to achieve a larger spatial superposition size than those reported in previous studies.

In this study, we also investigate the effects of varying several parameters on the maximum spatial superposition. Some parameter values differ from those listed in Table \ref{tab:1}. The parameters varied include the magnetic field gradient, the nonlinear bias magnetic field, and the mass of the nanodiamond particle. Accordingly, the following discussion is divided into three parts, each focusing on one of these parameters.

\subsection{Superposition Size for Different Nonlinear Magnetic Field Gradients}
\begin{figure}[htbp]
    \centering
    \includegraphics[width=\linewidth]{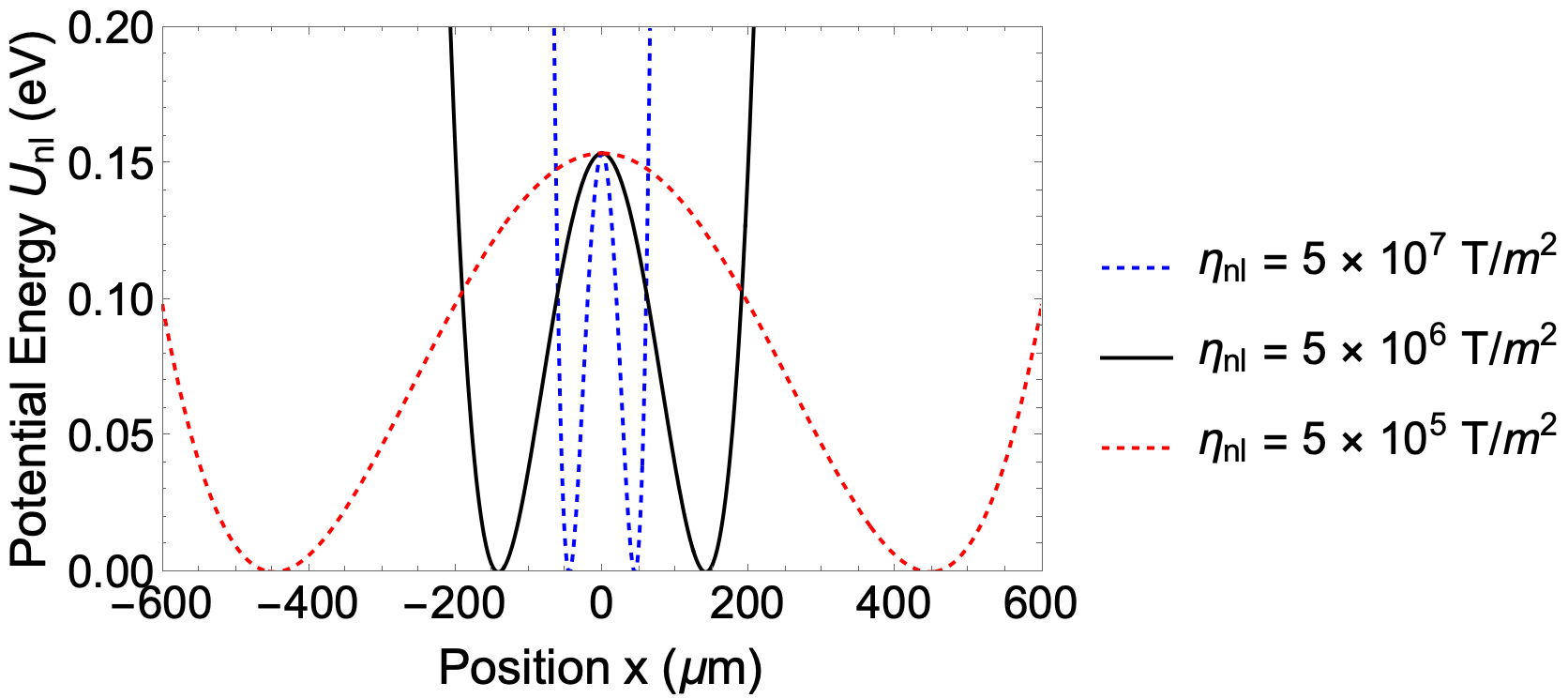}
    \caption{\small The nanodiamond potential energy as a function of position $x$ for different values of the nonlinear magnetic field gradient $\eta_{nl}$. The blue dashed, black solid, and red dashed curves correspond to $\eta_{nl}=5\times 10^{7}\,\mathrm{T/m^2}$, $\eta_{nl}=5\times 10^{6}\,\mathrm{T/m^2}$, and $\eta_{nl}=5\times 10^{5}\,\mathrm{T/m^2}$, respectively. Here, we use $m=10^{-15}\,\mathrm{kg}$ and $B_{0(nl)}=0.1\,\mathrm{T}$.
Note that the height of the potential is solely determined by $B_{0(nl)}$ contribution, e.g., $x=0, y=0$ in Eq.~\ref{pot-0}. By decreasing $B_{0(nl)}$ the height will decrease and for the same $\eta_{nl}$ the width where the potential vanishes will also decrease; hence the size of the superposition will decrease, which can be seen from Table.\ref{tab:3}.   }
\label{fig:5}
\end{figure}

In this subsection, we present the maximum spatial superposition for different values of the nonlinear magnetic field gradient ($\eta_{nl}$). The nonlinear magnetic field gradients are set to $5\times10^{7}\,\mathrm{T/m^2}$, $5\times10^{6}\,\mathrm{T/m^2}$, and $5\times10^{5}\,\mathrm{T/m^2}$. Varying the magnetic field gradient changes the shape of the Mexican-hat potential. Fig. \ref{fig:5} shows the potential profiles for each gradient. As the gradient increases, the width of the Mexican-hat potential decreases (as indicated by the reduced separation distance between its two minimum points). Using these gradients, we numerically calculate the maximum spatial superposition size and the corresponding SGI protocol duration. Table \ref{tab:2} summarises the results.
\begin{table}[htbp]
    \centering
    \begin{tabular}{ccc}
        \toprule
        $\eta_{nl}$ (T/m$^2$) & $t_{\text{total}}$ (s) & Max Superposition ($\mathrm{\mu m}$)\\
        \midrule
        $5\times 10^{7}$ & $0.10346$ & $126.491$ \\
        $5\times 10^{6}$ & $0.305$ & $400$ \\
        $5\times 10^{5}$ & $0.89346$ & $1264.91$ \\
        \bottomrule
    \end{tabular}
    \caption{\small Summary of the maximum spatial superposition for different values of $\eta_{nl}$. The analytical derivation of the maximum spatial superposition size is presented in Appendix \ref{ApenB}. As $\eta_{nl}$ increases, both the maximum spatial superposition and the SGI protocol duration decrease, and vice versa. See the discussion in the caption of Fig.~\ref{fig:5}. The maximum size of the superposition is governed by $\eta_{nl}$ for a given $B_{0(nl)}$.}
    \label{tab:2}
\end{table}

Table \ref{tab:2} shows that the maximum spatial superposition size is correlated with the nonlinear magnetic field gradient. As shown in Fig. \ref{fig:5}, the width of the Mexican-hat potential is inversely related to the gradient. Consequently, a wider potential leads to a larger maximum spatial superposition. The SGI protocol also lasts longer because the nanodiamond particle travels a longer trajectory as the gradient decreases. In this case, the largest maximum spatial superposition, approximately $\sim1264\,\mathrm{\mu m}$, is obtained for a gradient of $5\times10^{5}\,\mathrm{T/m^2}$.

\subsection{Superposition Size for Different Nonlinear Bias Magnetic Fields}

\begin{figure}[htbp]
    \centering
    \includegraphics[width=\linewidth]{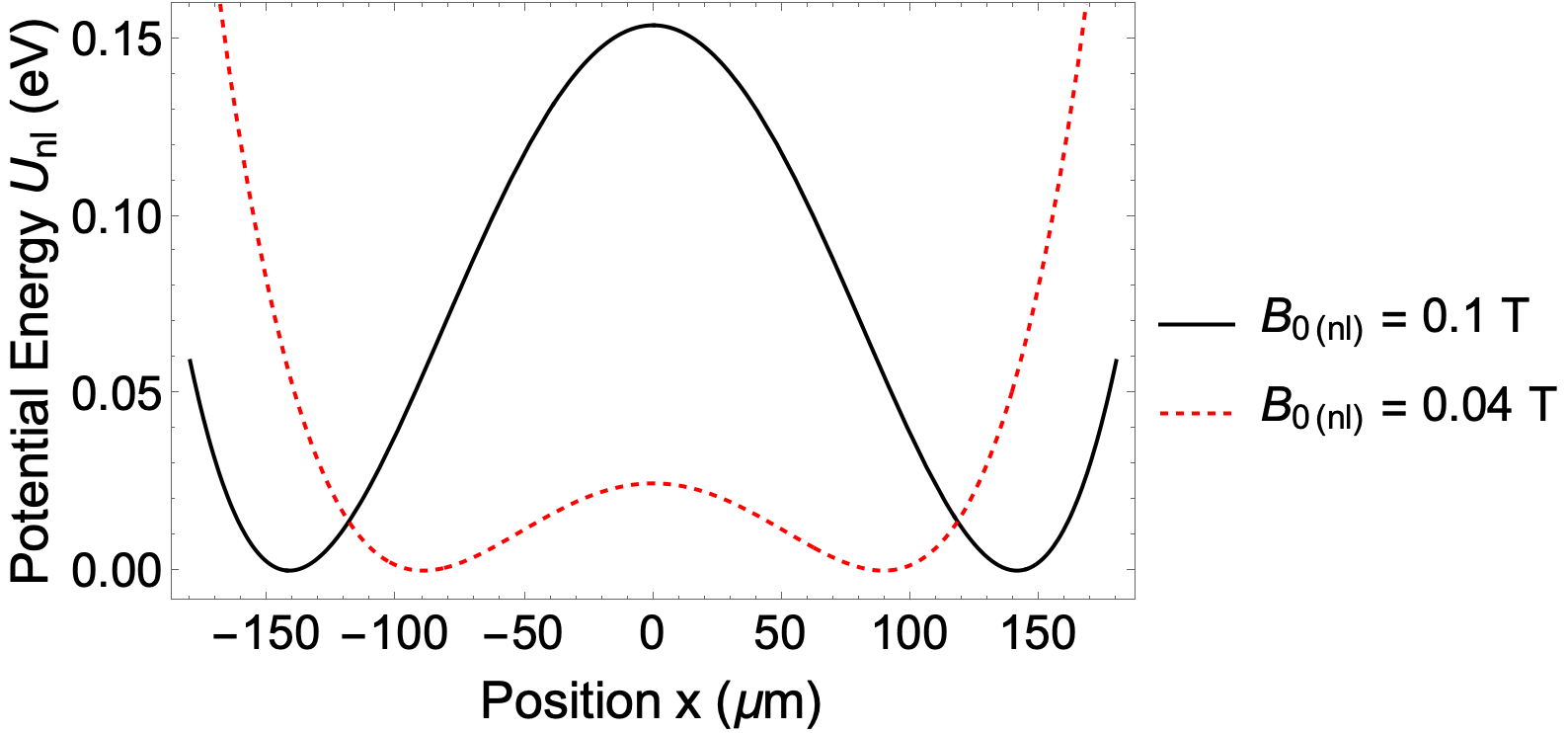}
    \caption{\small  Nanodiamond potential energy as a function of position $x$ for different values of the nonlinear bias magnetic field $B_{0(nl)}$. The red and black curves correspond to $B_{0(nl)}=0.04\,\mathrm{T}$ and $B_{0(nl)}=0.1\,\mathrm{T}$, respectively. Here, we use $m=10^{-15}\,\mathrm{kg}$ and $\eta_{nl}=5\times 10^{6}\,\mathrm{T/m^2}$. Note that the height of the potential changes; see Eq.~\ref{pot-0}, and Fig.~\ref{fig:5}. The results are tabulated in Table.~\ref{tab:3}.}
\label{fig:6}
\end{figure}

In this subsection, we present the maximum spatial superposition for two different nonlinear bias magnetic fields, $B_{0(nl)}=0.1\,\mathrm{T}$ and $B_{0(nl)}=0.04\,\mathrm{T}$. The maximum spatial superposition obtained for these two bias magnetic fields is summarized in Table \ref{tab:3}. Similar to the previous case, varying the nonlinear bias magnetic field also changes the shape of the Mexican-hat potential. The potential profiles corresponding to these two bias magnetic fields are shown in Fig. \ref{fig:6}. As the nonlinear bias magnetic field decreases, the width of the potential also decreases. Consequently, the maximum spatial superposition becomes smaller (see Table \ref{tab:3}). However, the duration of the SGI protocol does not follow the same trend because of the difference in the height of the Mexican-hat potential. Thus, as the nonlinear bias magnetic field decreases, the duration of the protocol increases. For a nonlinear bias magnetic field of $B_{0(nl)}=0.04\,\mathrm{T}$, the maximum spatial superposition is $\sim252\,\mathrm{\mu m}$.

\begin{table}[htbp]
    \centering
    \begin{tabular}{ccc}
        \toprule
        $B_{0(nl)}$ (T) & $t_{\text{total}}$ (s) & Max Superposition ($\mathrm{\mu m}$)\\
        \midrule
        $0.1$ & $0.305$ & $400$ \\
        $0.04$ & $0.48546$ & $252.982$ \\
        \bottomrule
    \end{tabular}
    \caption{\small Summary of the maximum spatial superposition for different values of $B_{0(nl)}$. The analytical derivation of the maximum spatial superposition size is presented in Appendix \ref{ApenB}. The maximum spatial superposition becomes smaller as $B_{0(nl)}$ is reduced. See Fig.~\ref{fig:5}, see also Fig.~\ref{fig:6} for the explanation. As we decrease the bias magnetic field $B_{0(nl)}$, the potential height decreases and thus the spatial superposition size, which depends on the potential vanishing.}
    \label{tab:3}
\end{table}

\subsection{Spatial Superposition for Different Masses}
\begin{figure}[htbp]
    \centering
    \includegraphics[width=\linewidth]{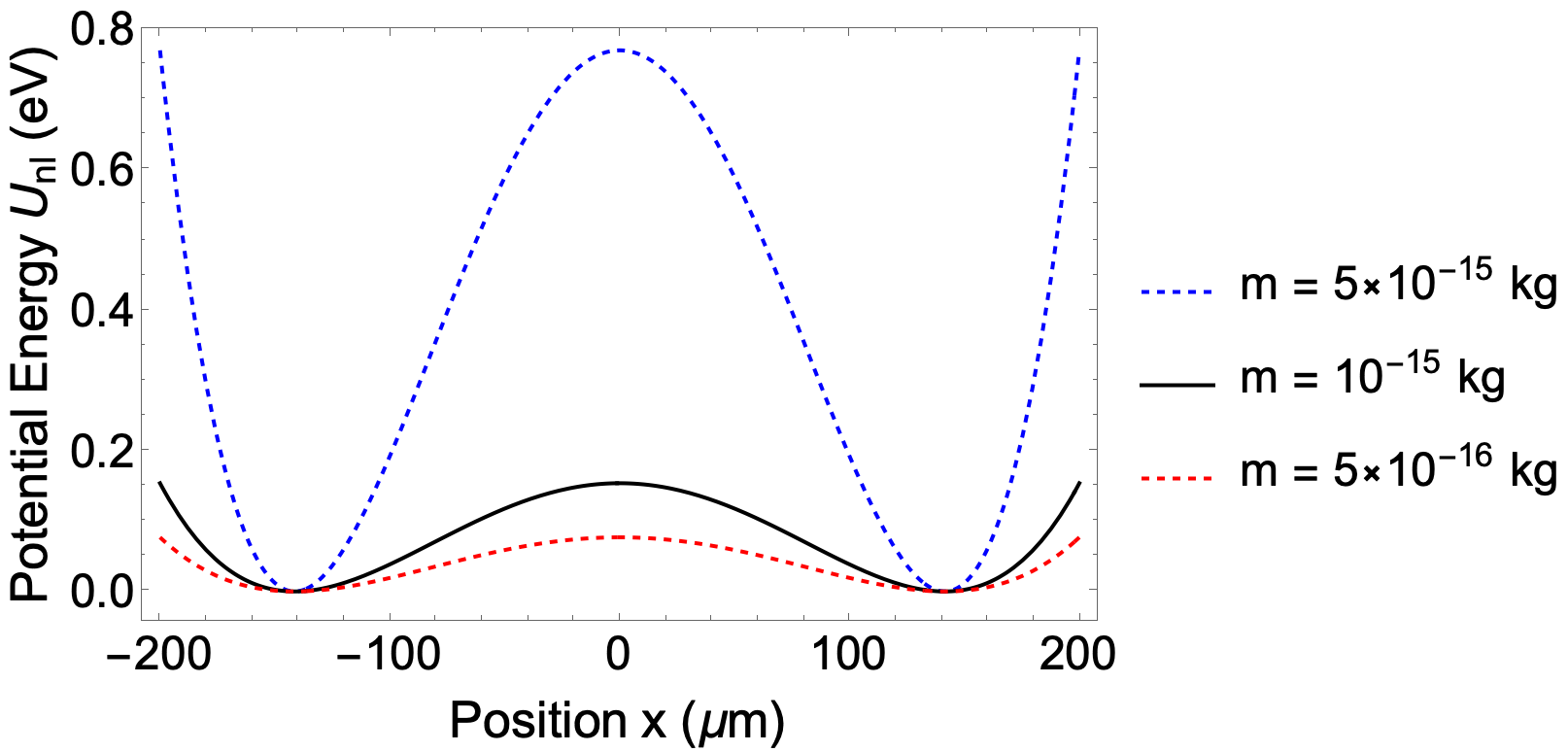}
    \caption{\small  Nanodiamond's potential energy as a function of position $x$ for different values of the nanoparticle's mass $m$. The blue dashed, black solid, and red dashed curves correspond to $m=5\times 10^{-15}\,\mathrm{kg}$, $m=10^{-15}\,\mathrm{kg}$, and $m=5\times10^{-16}\,\mathrm{kg}$. Here, we use $B_{0(nl)}=0.1\,\mathrm{T}$ and $\eta_{nl}=5\times 10^{6}\,\mathrm{T/m^2}$.}
\label{fig:7}
\end{figure}

\begin{table}[htbp]
    \centering
    \begin{tabular}{ccc}
        \toprule
        Mass (kg) & $t_{\text{total}}$ (s) & Max Superposition ($\mathrm{\mu m}$)\\
        \midrule
        $5\times10^{-15}$ & $0.34446$ & $400$ \\
        $10^{-15}$ & $0.305$ & $400$ \\
        $5\times10^{-16}$ & $0.29836$ & $400$ \\
        \bottomrule
    \end{tabular}
    \caption{\small Summary of the maximum spatial superposition for different values of $m$. The analytical derivation of the maximum spatial superposition size is presented in Appendix \ref{ApenB}. The maximum spatial superposition remains unchanged as the mass varies. The superposition size remains the same since we have the same bias magnetic field $B_{0(nl)}=0.1$~T, and the value of $\eta_{nl}=5\times 10^{6}~{\rm T/m^2}$. By decreasing the bias magnetic field, we reduce the potential height, and the spatial superposition size decreases as well. See Table.~\ref{tab:3}. The total time required to complete the interferometry is very similar in all three cases, because the particle spends most of the time during phase II, which is independent of the $NV$-spin, but depends solely on the induced diamagnetic term. The latter depends on the bias magnetic field, which is similar in all the three cases. }
    \label{tab:4}
\end{table}

In this subsection, we present the maximum spatial superposition for different masses of the nanodiamond particle, as summarised in Table \ref{tab:4}. We consider three different masses, $m=5\times 10^{-15}\,\mathrm{kg}$, $m=10^{-15}\,\mathrm{kg}$, and $m=5\times10^{-16}\,\mathrm{kg}$. The Mexican-hat potential profiles corresponding to these masses are shown in Fig.\ref{fig:7}. All three potentials have the same minimum points (because the positions of the minimum points of the Mexican-hat potential are independent of mass; see Eq. (\ref{eq:20})), but their peak heights are different.

Unlike the previous case, the maximum spatial superposition remains nearly unchanged as the mass varies. This is because the positions of the minimum points of the Mexican-hat potential remain unchanged, even though the potential heights differ. Meanwhile, the total duration of the protocol changes because variations in the mass affect the nanodiamond's velocity at the end of Stage I and, consequently, the total protocol duration. Nevertheless, this change is relatively small.

\section{Wave Packet Evolution}\label{Sec7}
The discussion in this section is divided into two parts. The first part focuses on the evolution of the wave packet in a harmonic potential, while the second part discusses its evolution in a Mexican-hat potential.

\subsection{Wave Packet in a Harmonic Potential}
When the linear magnetic field is active, the nanodiamond has a {\it Gaussian-shaped wave packet} (GSWP). The nanoparticle is trapped in a harmonic potential, and its initial wave packet is also a GSWP. We use the path-integral method to obtain the wave-packet expression; see~\cite{Zhou:2024spin}. The detailed derivation is provided in Appendix \ref{ApenA2}. Thus, the wave packet in the harmonic potential can be expressed as follows
\begin{widetext}
\begin{eqnarray}\label{eq:15}
\psi(x,t)=N(t)\,\,\exp \Bigg\{ -\frac{(x-x_c(t))^2}{4\,{\sigma}^2(t)}+\,i\,\left(\frac{a(t)}{4}\,{x}^2+b(t)\,x+c(t)\right)\Bigg\},
\end{eqnarray}
where
\begin{eqnarray}
\sigma^H(t)&=&\sigma_0\,\,\Bigg[\left(\frac{a_0\,\hbar}{2\,m\omega_{lx}}\,\,\sin (\omega_{lx}\,t)+\cos (\omega_{lx}\,t)\right)^2+\frac{\hbar^2}{4\,m^2\,\omega^2_{lx}\,\sigma^4_0}\,\,\sin^2 (\omega_{lx}\,t)\Bigg]^{1/2}\label{eq:16}
\\
\nonumber\\
x^H_c(t)&=&\frac{\hbar\,a_0\,x_0}{2\,m\,\omega_{lx}}\sin (\omega_{lx}\,t)+x_0\,\cos (\omega_{lx}\,t)+\frac{\hbar\,b_0}{m\,\omega_{lx}}\,\,\sin (\omega_{lx} t),\label{eq:17}
\end{eqnarray}
\end{widetext}
Here, $\sigma^H(t)$ denotes the spatial width of the wave packet, while $x^H_c(t)$ represents the position of the classical equation of motion. The superscript "H" in Eqs. (\ref{eq:16}) and (\ref{eq:17}) indicates that these quantities correspond to the harmonic potential. The expressions for the imaginary part of the wave-packet exponent ($a(t)$, $b(t)$, and $c(t)$) are provided in Appendix \ref{ApenA2} (Eqs. (\ref{eq:A35})-(\ref{eq:A37}). The initial parameters of the GSWP are chosen as follows
\begin{align}\label{eq:19}
N_0&=\frac{1}{\left(2\pi\sigma^2_0\right)^{1/4}},\,\,\,\,\,\,\,\,\,a_0=0,\nonumber\\
b_0&=\frac{p_0}{\hbar}=\frac{m\,v_0}{\hbar},\,\,\,\,\,\,\,\,\,c_0=-\frac{p_0\,x_0}{\hbar}=-\frac{m\,v_0\,x_0}{\hbar},\nonumber\\
\end{align}
where $x_0$ and $p_0$ denote the initial position and momentum of the nanodiamond particle, respectively. The parameters in Eq. (\ref{eq:19}) are chosen to focus on how the initial position and momentum affect the wave function and the interference contrast.

\subsection{Effective Wave Packet in a Mexican-hat Potential}

\begin{figure*}[t]
\centering
\includegraphics[width=0.7\textwidth]{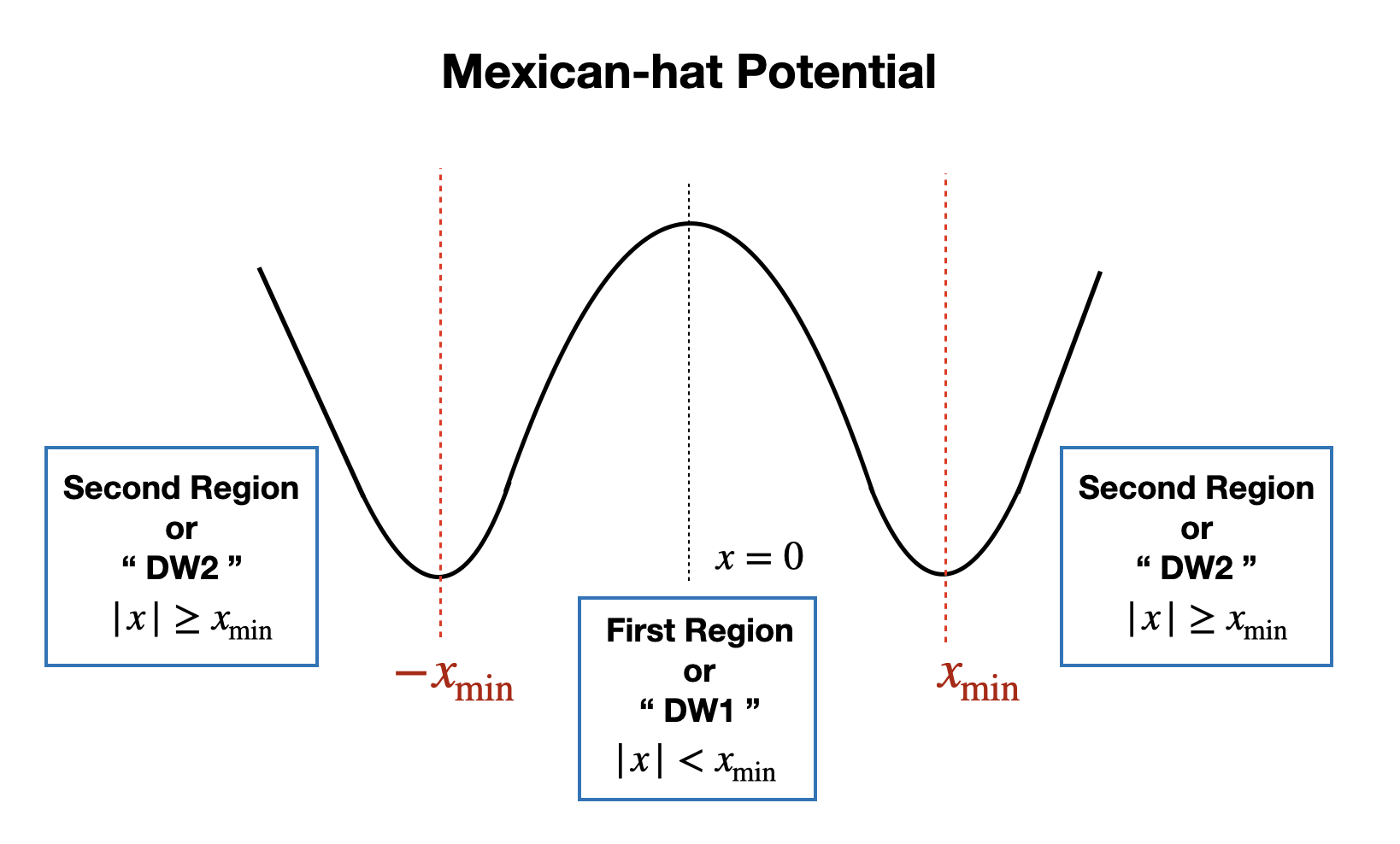}
\caption{\small To determine the wave function of the nanodiamond particle in the Mexican-hat potential, we consider two regions, labeled as "DW1'' and "DW2''. The first region covers the position range $|x|<x_{\min}$, while the second region covers $|x|\geq x_{\min}$. In the first region, the wave function is approximated by the wave function corresponding to an inverted harmonic oscillator potential. In the second region, it is approximated by the wave function corresponding to a harmonic oscillator potential, with equilibrium points at $x=\pm x_{\min}$. Details of these approximations are provided in Appendix \ref{ApenA1}. Note that we have only approximated the wavefunction from the inverted harmonic oscillator in region DW1 to a harmonic potential in region DW2. We do not divide the full potential into two different potentials. The boundary between these two wave functions is located at $x=\pm x_{\min}$, where the wave-packets width and classical positions obtained from the two approximations match, such that $\sigma^{DW2}\approx\sigma^{DW1}$ and $x^{DW2}_c\approx x^{DW1}_c$. At these points, $\sin (\sqrt{2}\,\omega_{nlx}\,t)\approx 0$ and $\cos (\sqrt{2}\,\omega_{nlx}\,t)\approx \pm1$. Therefore, from equations (\ref{eq:23}) and (\ref{eq:x_cDW2}), we can obtain these two relations, since the initial wave-packet width ($\sigma_0$) and classical position ($x_c$) in region DW2 are given by those from the preceding region, namely, DW1.
}
\label{fig:8}
\end{figure*}

To describe the wave function of the nanodiamond particle in the Mexican-hat potential, we consider two regions, as illustrated in Fig. (\ref{fig:8}). The first region corresponds to $|x|<x_{\min}$, where the wave function is approximated by that of a particle in an inverted harmonic oscillator potential. Meanwhile, the second region corresponds to $|x|\geq x_{\min}$, where the wave function is approximated by that of a particle in a harmonic oscillator potential. The boundaries between these two regions are located at $x=\pm x_{\min}$, corresponding to the minimum points of the Mexican-hat potential. Mathematically, the positions of these minimum points are given by
\begin{equation}\label{eq:20}
x_{\min}=\sqrt{\frac{\left(\omega^2_{nl}-\omega^2_x\right)}{2\kappa^2_{nl}}}.
\end{equation}
This expression is obtained by differentiating the potential energy in Eq. (\ref{eq:7}) with respect to $x$ and setting the derivative equal to zero.

Throughout the SGI protocol, the nanodiamond particle crosses the positions $\pm x_{\min}$ twice. The first crossing occurs as the particle moves away from $x=0$, while the second occurs as it moves back toward its original position. Consequently, there are two distinct times, $\big(t^{(1)}_{\min}$ and $t^{(2)}_{\min}\big)$, at which the particle satisfies $x(t^{(1)}_{\min})=x(t^{(2)}_{\min})=x_{\min}$. For the SGI protocol configuration shown in Fig. \ref{fig:4}, these two times are $t^{(1)}_{\min}\simeq0.1617\,\,\mathrm{s}$ and $t^{(2)}_{\min}\simeq0.1933\,\,\mathrm{s}$, respectively.

Based on this approach, the wave function in the Mexican-hat potential can be effectively expressed in the form of a GSWP. Accordingly, the wave function follows the expression given in Eq. (\ref{eq:15}). However, the classical equation of motion ($x_c(t)$)  and the spatial width of the wave packet($\sigma(t)$) take different forms in each region. These two quantities are given by
\begin{widetext}
\begin{eqnarray}
\sigma^{DW1}(t)&=&\sigma_0\,\,\Bigg[\left(\frac{a_0\,\hbar}{2\,m\,\omega_{nlx}}\,\,\sinh (\omega_{nlx}\,t)+\cosh (\omega_{nlx}\,t)\right)^2+\frac{\hbar^2}{4\,m^2\,\omega^2_{nlx}\,\sigma^4_0}\,\,\sinh^2 (\omega_{nlx}\,t)\Bigg]^{1/2},\label{eq:21}
\\
x^{DW1}_c(t)&=&\frac{\hbar\,a_0\,x_0}{2\,m\,\omega_{nlx}}\sinh (\omega_{nlx}\,t)+x_0\,\cosh (\omega_{nlx}\,t)+\frac{\hbar\,b_0}{m\,\omega_{nlx}}\,\,\sinh (\omega_{nlx} t).
\end{eqnarray}
These expressions correspond to the first region and are valid over the time intervals $t_1<t\leq t^{(1)}_{\min}$ and $t^{(2)}_{\min}<t\leq t_2$. The superscript ``DW1'' indicates that the corresponding quantity refers to the first region of the Mexican-hat potential. Meanwhile, in the second region, these two quantities are given by
\begin{eqnarray}
\sigma^{DW2}(t)&=&\sigma_0\,\,\Bigg[\left(\frac{a_0\,\hbar}{2\sqrt{2}\,\,m\,\omega_{nlx}}\,\,\sin (\sqrt{2}\,\omega_{nlx}\,t)+\cos (\sqrt{2}\,\omega_{nlx}\,t)\right)^2+\frac{\hbar^2}{8\,m^2\,\omega^2_{nlx}\,\sigma^4_0}\,\,\sin^2 (\sqrt{2}\,\omega_{nlx}\,t)\Bigg]^{1/2},\label{eq:23}
\\
\nonumber\\
x^{DW2}_c(t)&=&\frac{a_0\,x_0\,\,\hbar}{2\sqrt{2}\,m\,\omega_{nlx}}\,\,\sin (\sqrt{2}\,\omega_{nlx}\,t)+x_0\,\cos (\sqrt{2}\,\omega_{nlx}\,t)+\frac{\hbar\,b_0}{\sqrt{2}\,m\,\omega_{nlx}}\,\,\sin (\sqrt{2}\,\omega_{nlx} t)+\frac{F_0\,\left(1-\cos (\sqrt{2}\,\omega_{nlx} t)\right)}{2\,\omega^2_{nlx}}.\label{eq:x_cDW2}\nonumber\\
\end{eqnarray}
\end{widetext}
These expressions are valid over the time interval $t^{(1)}_{\min}<t\leq t^{(2)}_{\min}$. The superscript ``DW2'' indicates that the corresponding quantity refers to the second region of the Mexican-hat potential. The derivation of these equations, together with the expressions for the other parameters ($a(t)$, $b(t)$, and $c(t)$), is provided in Appendix \ref{ApenA1}. In the following section, the wave function obtained using this approach will be used to calculate the interference contrast.

\section{Wave Packet Contrast}\label{Sec8}
If the wave packets associated with the left and right arms of the SGI are denoted by $\psi_L(x,t)$ and $\psi_R(x,t)$, respectively, the interference contrast can be calculated as~\cite{Japha:2022, japha2021unified, Zhou:2024pdl, Zhou:2024spin}
\begin{eqnarray}\label{eq:24}
C(t) := \int\,dx\,\,\psi^*_L(x,t)\,\psi_R(x,t)
\end{eqnarray}
In this study, we approximate the nanodiamond wave function throughout the SGI protocol with a {\it Gaussian-shaped wave packet} (GSWP). Accordingly, by considering only the differences in the classical positions ($x_c(t)$) and momentum of the wave packets (where the momentum is characterised by the parameter $b(t)$), the contrast in Eq.~(\ref{eq:24}) becomes
\begin{eqnarray}\label{eq:25}
C(t) \approx \exp\left[-\frac{\Delta x^2}{8\,\sigma^2(t)}-\frac{\sigma^2(t)\,\Delta b^2}{2}\right],
\end{eqnarray}
A detailed derivation of this expression can be found in Ref. \cite{Zhou:2024spin,Rizaldy:2026cln}. Where
\begin{eqnarray}
\Delta x&=&x_R-x_L,\nonumber\\
\Delta b&=&b_R-b_L,
\end{eqnarray}
Here, $x_L$ and $x_R$ denote the classical positions of the wave packets in the left and right arms of the SGI, respectively. Similarly, $b_L$ and $b_R$ denote the values of the parameter $b$ associated with the respective arms of the SGI, which are related to their classical momenta.

The discussion in this section is divided into two parts. The first part examines the interference contrast in the presence of magnetic field fluctuations~\cite{Moorthy:2025fnu, Fragolino:2023}, while the second part investigates the interference contrast in the presence of initial position and velocity deviations~\cite{Schut:2023eux}. 

\subsection{Fluctuations in Magnetic Field}\label{Subsec8a}

In this subsection, we examine how magnetic-field fluctuations affect interference contrast. If magnetic-field-gradient fluctuations occur in one SGI arm, they may prevent the wave packets from recombining perfectly at the end of the protocol; see~\cite{Moorthy:2025, Moorthy:2025fnu}. As a result, the interference contrast decreases. This loss of perfect recombination is associated with the Humpty-Dumpty problem in the Stern–Gerlach interferometer \cite{Englert:1988, Schwinger:1988, Scully:1989}.

\begin{figure}[htbp]
    \centering
    \begin{subfigure}{0.5\textwidth}
        \centering
        \includegraphics[width=\textwidth]{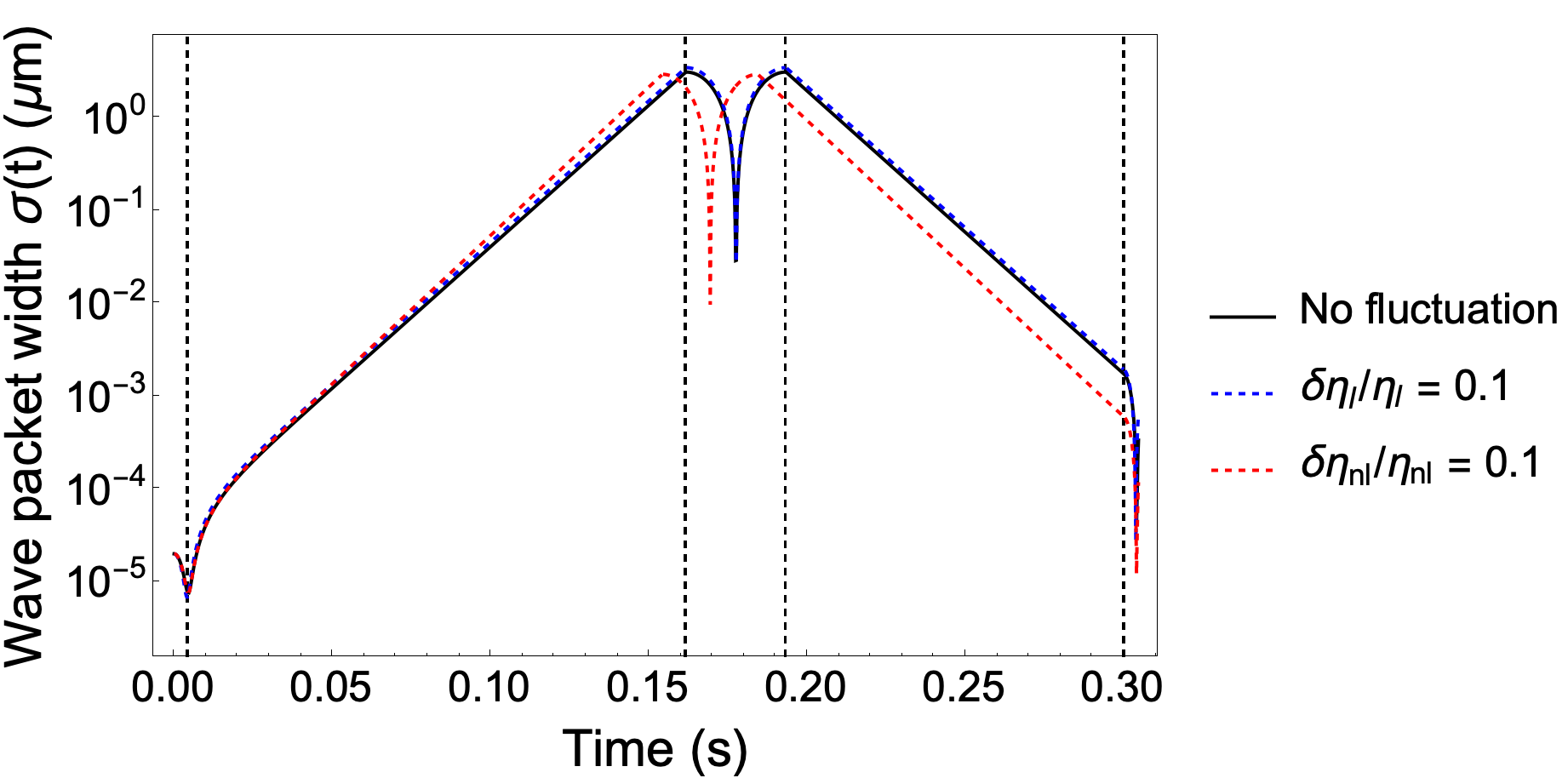}
        \caption{}
        \label{fig:9a}
    \end{subfigure}
    \hfill
    \begin{subfigure}{0.48\textwidth}
        \centering
        \includegraphics[width=\textwidth]{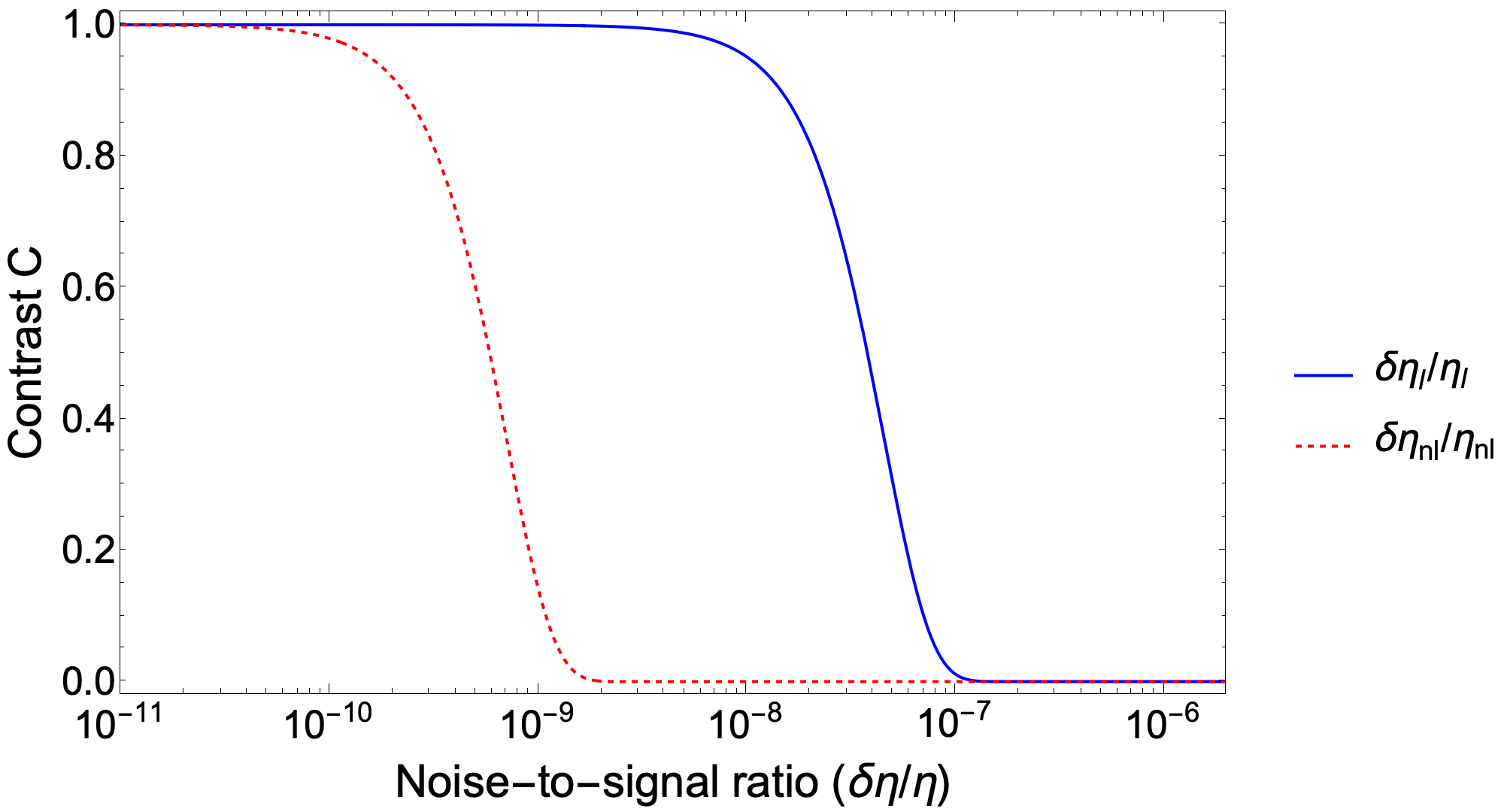}
        \caption{}
        \label{fig:9b}
    \end{subfigure}
    \caption{\small Figure (a) shows the wave-packet width, $\sigma(t)$, as a function of time. The black curve represents the wave-packet width in the absence of magnetic-field fluctuations, while the blue and red curves represent the wave-packet width in the presence of fluctuations in the linear ($\delta\eta_l/\eta_l=0.1$) and nonlinear ($\delta\eta_{nl}/\eta_{nl}=0.1$) magnetic-field gradients, respectively. The black dashed lines indicate the boundaries between the different stages and regions.  At the end of the SGI protocol, the wave-packet width is $\sim 3.3\times10^{-10}\,\,\mathrm{m}$, while its amplitude is $\sim 3.4\times10^4\,\,\mathrm{m^{-1/2}}$ (see Eq. (\ref{eq:N})). Fluctuations in both the linear and nonlinear magnetic-field gradients shift the wave-packet width curves, with the larger shift occurring in the presence of nonlinear magnetic-field gradient fluctuations. This is because fluctuations in the nonlinear magnetic-field gradient can shift the position of the minimum of the Mexican-hat potential. Meanwhile, Figure (b) shows the interference contrast as a function of the noise-to-signal ratio ($\delta\eta/\eta$). The blue curve represents fluctuations in the linear magnetic-field gradient ($\delta\eta_l/\eta_l$), while the red curve represents fluctuations in the nonlinear magnetic-field gradient ($\delta\eta_{nl}/\eta_{nl}$). We find that our SGI protocol is more sensitive to fluctuations in the nonlinear magnetic-field gradient, which is consistent with the results shown in Fig. (a). The parameters used are $m=10^{-15}\,\mathrm{kg}$, $x_0=0\,\,\mathrm{m}$, $v_0=0\,\,\mathrm{m/s}$, and $\sigma_0=2\times10^{-11}\,\mathrm{m}$.}
    \label{fig:9}
\end{figure}

Before discussing the interference contrast, we first examine the wave-packet width in linear and nonlinear magnetic fields. To do so, we calculate the wave-packet width by numerically iterating $\sigma(t)$ throughout Stages I–III in the following order: 

\begin{itemize}
\item Eq. (\ref{eq:16}) for $t\leq t_1$, 
\item Eq. (\ref{eq:21}) for $t_1<t\leq t^{(1)}_{\min}$, 
\item Eq.(\ref{eq:23}) for $t^{(1)}_{\min}<t\leq t^{(2)}_{\min}$, 
\item Eq.~(\ref{eq:21}) again for $t^{(2)}_{\min}<t\leq t_2$, 
\item and finally Eq.~(\ref{eq:16}) for $t_2<t\leq t_3$. 
\end{itemize}
We then plot the resulting wave-packet width as a function of time in Fig. \ref{fig:9a}~\footnote{Here, we choose the initial wave-packet width to be  $\sigma_0=2\times10^{-11}\,\mathrm{m}$, which is slightly larger than the position zero-point fluctuation, $\delta x^{zpf}=1.23\times10^{-11}\,\mathrm{m}$. Although experimentally preparing such a narrow wave packet would require highly precise confinement, we adopt this value for our analysis. This choice is motivated by the consideration that a larger initial wave-packet width could prevent the wave packets from recombining perfectly at the end of the protocol. For example, if we choose $\sigma_0=2\times10^{-10}\,\mathrm{m}$, the initial velocity deviation must be smaller than $10^{-1}\times \delta v^{zpf}$ for the wave packets to recombine (see Fig. \ref{fig:10b}). This requirement would be extremely difficult to achieve experimentally.}. As we can see in that figure, the wave-packet width initially increases and continues to do so until the nanodiamond particle reaches its turning point, where the maximum spatial superposition is achieved. After that, the wave-packet width decreases as the nanodiamond particle moves back toward its original position. It continues to decrease until the end of the SGI protocol. At certain points, the wave-packet width decreases sharply. This occurs when the nanodiamond particle is trapped in a harmonic potential (during Stage I, Stage III, and in the second region of Stage II). Due to the sharp curvature of the harmonic potential in these regions, the wave-packet width shrinks rapidly and returns to its original value within a short period of time. At the end of the SGI protocol, for $\sigma_0=2\times10^{-11}\,\mathrm{m}$, the wave-packet width reaches approximately $\sim3.3\times 10^{-10}\,\mathrm{m}$, which is slightly larger than its initial value by a factor of $\sim\mathcal{O}(10)$. Since the wave packet is a GSWP, its amplitude can also be determined using the following relation
\begin{equation}\label{eq:N}
N(t)=\left(\frac{1}{2\pi\,\sigma^2(t)}\right)^{1/4}.
\end{equation}
This relation is obtained by normalizing the wave function for the wave packet given in equation (\ref{eq:15}). Using this equation, we find that the wave-packet amplitude at the end of the protocol is approximately $\sim 3.4\times10^4\,\,\mathrm{m^{-1/2}}$.

Fluctuations in the linear or nonlinear magnetic-field gradients cause the wave-packet width curve to shift compared with the case with no fluctuations, as shown in Fig. \ref{fig:9a}. As the fluctuations in the nonlinear magnetic-field gradient increase, the wave-packet width curve shifts to the left. Conversely, fluctuations in the linear magnetic-field gradient cause the wave-packet width curve to shift slightly to the right. The shift caused by fluctuations in the nonlinear magnetic-field gradient is more pronounced because these fluctuations change the positions of the potential minimum points in Stage II (see Fig. \ref{fig:5}). This means that the time available for the wave-packet width to expand becomes shorter, causing the wave-packet width curve to shift to the left. In contrast, fluctuations in the linear magnetic-field gradient mainly affect Stages I and III. Therefore, the time available for the wave-packet width to expand is only slightly affected by these fluctuations, resulting in a smaller shift of the wave-packet width curve compared with that caused by fluctuations in the nonlinear magnetic-field gradient. These changes in the wave-packet width can affect the overlap between the two wave packets at the end of the SGI protocol. Therefore, we also calculate the interference contrast in the presence of magnetic-field gradient fluctuations.

To investigate the effect of magnetic-field fluctuations on the interference contrast, the quantities $\Delta x$ and $\Delta b$ in the presence of a small fluctuation in the magnetic-field gradient ($\delta\eta$) in one of the interference arms can be written as
\begin{eqnarray}\label{eq:28}
\Delta x&=&x\left(\eta+\delta \eta,\,\,t\right)-x\left(\eta,\,\,t\right)\nonumber\\
\Delta b&=&b\left(p\left(\eta+\delta \eta\right),\,\,t\right)-b\left(p(\eta),\,\,t\right),
\end{eqnarray}
Here, the parameter $b$ is related to the wave packet's classical momentum and can therefore be expressed as a function of momentum. Consequently, the deviation in $b$ arises from the momentum change induced by fluctuations in the magnetic-field gradient.

In this analysis, we consider two scenarios. 
The first scenario involves fluctuations only in the linear magnetic field (Stages I and III), denoted by $\delta\eta_l$. The second scenario involves fluctuations only in the nonlinear magnetic field (Stage II), denoted by $\delta\eta_{nl}$. 

For each scenario, we add either $\delta\eta_l$ or $\delta\eta_{nl}$ to the magnetic-field gradient used in $x(\eta,t)$ and $b(\eta,t)$ for one of the two arms. We calculate the interference contrast numerically using Eq.~(\ref{eq:25}). In this equation, $\Delta x$ represents the position difference between the left and right arms of the SGI at the end of the protocol (see Eq.~ (\ref{eq:28})). To obtain this quantity, we numerically solve the equations of motion (Eqs.~(\ref{eq:12}) (\ref{eq:A5} and (\ref{eq:A22})) throughout Stages I–III. Meanwhile, $\Delta b$ represents the difference in the parameter $b$ between the left and right arms of the SGI at the end of the protocol (see Eq. (\ref{eq:28})). Here, we calculate the parameter $b$ for the left and right arms by numerically iterating it from Stage I to Stage III in the following order: 

\begin{itemize}

\item Eq.~(\ref{eq:A36}) for $t\leq t_1$, 

\item Eq. (\ref{eq:A17}) for $t_1<t\leq t^{(1)}_{\min}$, 

\item Eq. (\ref{eq:A27}) for $t^{(1)}_{\min}<t\leq t^{(2)}_{\min}$, 

\item Eq. (\ref{eq:A17}) for  $t^{(2)}_{\min}<t\leq t_2$, 

\item and finally Eq. (\ref{eq:A36}) for $t_2<t\leq t_3$.
\end{itemize}

We also calculate $\sigma(t)$ by numerically iterating it from Stage I to Stage III, following a procedure similar to that used to obtain Fig. \ref{fig:9a}. The results of these calculations are plotted in Fig. \ref{fig:9b}. Since the interference contrast depends on the magnetic-field gradient ($\eta$) and its fluctuation ($\delta \eta$), it can therefore be expressed as a function of the noise-to-signal ratio $(\delta \eta/\eta)$, as presented in Fig. \ref{fig:9b}.

 We find that the interference contrast remains close to one (corresponding to $99\%$ recombination) as long as the noise-to-signal ratio is below $\sim10^{-9}$ for nonlinear magnetic-field gradient fluctuations ($\delta\eta_{nl}/\eta_{nl}$) and below $\sim 10^{-7}$ for linear magnetic-field gradient fluctuations ($\delta\eta_l/\eta_l$). This indicates that the proposed SGI protocol is more tolerant of linear magnetic-field gradient fluctuations than of nonlinear magnetic-field gradient fluctuations. These results are consistent with Fig. \ref{fig:9a}, which shows that fluctuations in the nonlinear magnetic-field gradient cause a larger shift in the wave-packet width.
 
 Compared with previous studies \cite{Zhou:2024spin,Moorthy:2025,Rizaldy:2026cln}, our results show an improvement of almost $3–4$ orders of magnitude in the tolerance to nonlinear magnetic-field gradient fluctuations while maintaining $99\%$ interference contrast. This improvement may be attributed to the smaller number of stages in which the nonlinear magnetic field is applied in our protocol, making it more robust against fluctuations. Unlike the protocols considered in previous studies, our protocol involves only one stage in which the nonlinear magnetic field is applied. Consequently, the possibility of noise affecting the linear magnetic field is reduced. Overall, these results indicate that the SGI protocol considered in this study exhibits relatively good tolerance to magnetic-field gradient fluctuations.

\subsection{Initial Position and Velocity Deviations}\label{Sec8b}

\begin{figure}[htbp]
    \centering
    \begin{subfigure}{0.5\textwidth}
        \centering
        \includegraphics[width=\textwidth]{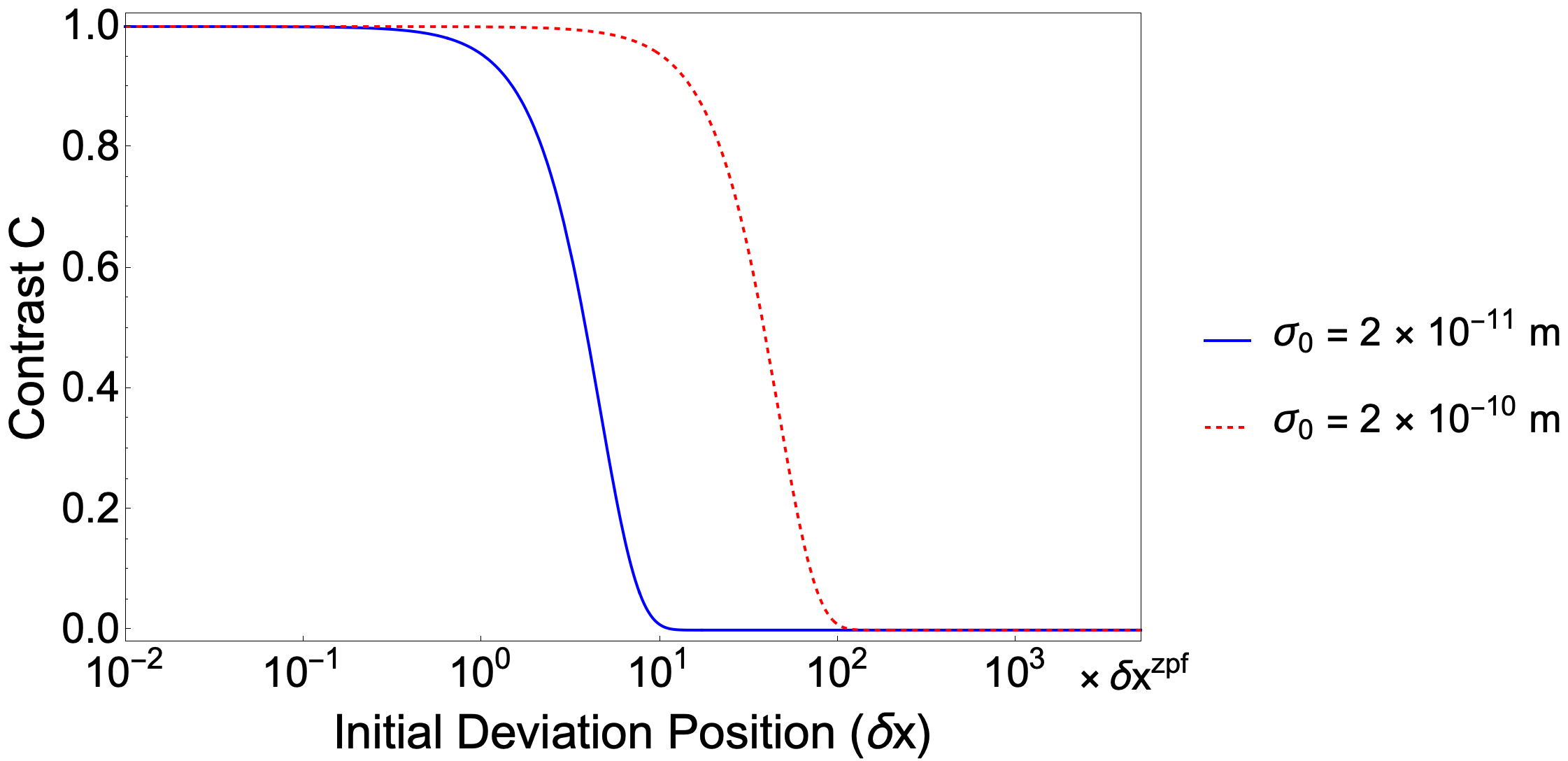}
        \caption{}
        \label{fig:10a}
    \end{subfigure}
    \hfill
    \begin{subfigure}{0.5\textwidth}
        \centering
        \includegraphics[width=\textwidth]{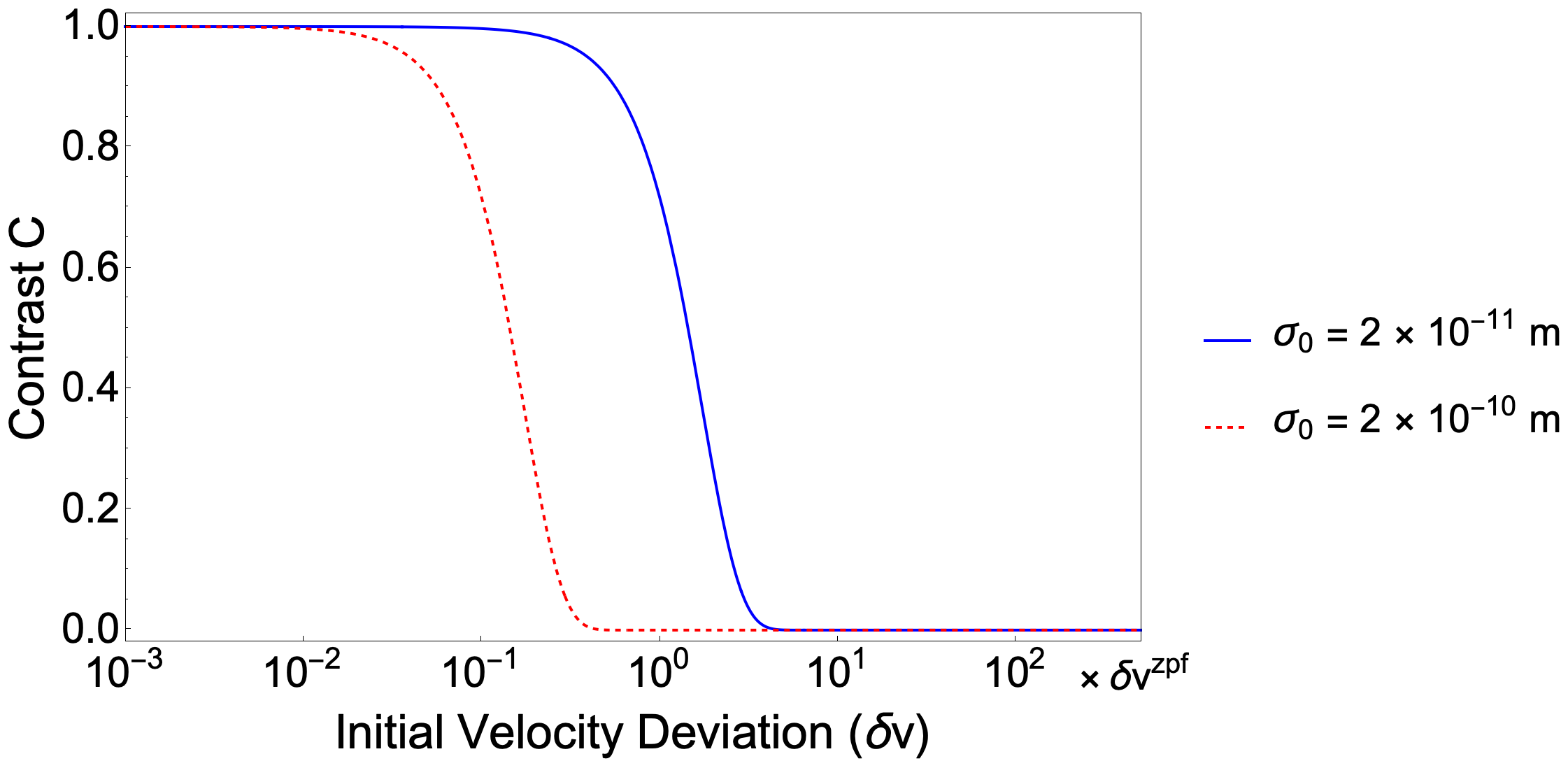}
        \caption{}
        \label{fig:10b}
    \end{subfigure}
    \caption{\small Figure (a) shows the interference contrast as a function of the initial position deviation, expressed in units of the position zero-point fluctuation, $\delta x^{zpf}=\sqrt{\hbar/2\,m\,\omega_{lx}}\sim1.23\times10^{-11}\,\,\mathrm{m}$. Figure (b) shows the interference contrast as a function of the initial velocity deviation, expressed in units of the velocity zero-point fluctuation, $\delta v^{zpf}=\sqrt{\hbar\,\omega_{lx}/2\,m}\sim4.3\times10^{-9}\,\,\mathrm{m/s}$. In both figures, we consider two different values of $\sigma_0$, with the blue curve representing $\sigma_0=2\times10^{-11}\,\mathrm{m}$ and the red curve representing $\sigma_0=2\times10^{-10}\,\mathrm{m}$. We find that the most relaxed initial conditions for both position and velocity deviations are obtained for $\sigma_0=2\times 10^{-11}\,\,\mathrm{m}$. This choice allows the wave packets to achieve $99\%$ recombination for $\delta x<10\times \delta x^{zpf}$ and $\delta v \lesssim \delta v^{zpf}$. However, achieving this initial wave-packet width requires a highly effective cooling system to cool the nanodiamond before the SGI protocol begins. The mass of the nanodiamond particle considered here is $m=10^{-15}\,\mathrm{kg}$.}
    \label{fig:10}
\end{figure}

In this study, we also examine how deviations in the nanodiamond's initial position and velocity affect the interference contrast. As in the previous case, deviations in the initial position and velocity in one SGI arm can affect the final positions and momenta of the wave packets, preventing the two wave packets from overlapping perfectly during the recombination stage. The quantities $\Delta x$ and $\Delta b$ in the presence of an initial position deviation in one of the SGI arms are defined as follows
\begin{eqnarray}
\Delta x&=&x\left(x_0+\delta x,\,\,t\right)-x\left(x_0,\,\,t\right)\nonumber\\
\Delta b&=&b\left(p\left(x_0+\delta x\right),\,\,t\right)-b\left(p(x_0),\,\,t\right),
\end{eqnarray}
where  $\delta x$ denotes the deviation in the initial position of the nanodiamond particle. Meanwhile, for a deviation in the initial velocity, $\Delta x$ and $\Delta b$) are defined as
\begin{eqnarray}
\Delta x&=&x\left(v_0+\delta v,\,\,t\right)-x\left(v_0,\,\,t\right)\nonumber\\
\Delta b&=&b\left(p\left(v_0+\delta v\right),\,\,t\right)-b\left(p(v_0),\,\,t\right),
\end{eqnarray}
where $\delta v$ denotes the deviation in the initial velocity of the nanodiamond particle.

The interference contrast for deviations in the initial position or velocity is calculated numerically using the same procedure as that described in Subsection \ref{Subsec8a}. The position difference $(\Delta x)$ is obtained by solving the equations of motion throughout Stages I–III. Similarly, the difference in the parameter $b$ ($\Delta b$) and the wave-packet width $(\sigma)$ are calculated by iterating them throughout Stages I–III. However, instead of adding magnetic-field gradient fluctuations, we add either an initial position deviation ($\delta x$) or an initial velocity deviation ($\delta v$) to $x (x_0, v_0, t)$ and $b (x_0, p(v_0), t)$, respectively, for one of the SGI arms. The results of these calculations are presented in Figs. \ref{fig:10a} and \ref{fig:10b}. Here, the initial position deviation ($\delta x$) and initial velocity deviation ($\delta v$) are expressed in units of their respective zero-point fluctuations (see the caption of Fig. \ref{fig:10}).

Fig. \ref{fig:10a} shows that, for an initial wave-packet width of $\sigma_0=2\times10^{-11}\,\mathrm{m}$, the interference contrast remains at $99\%$ recombination as long as the initial position deviation satisfies $\delta x <10\times \delta x^{zpf}$. This result is better than that obtained for the initial velocity deviation, for which the interference contrast remains at $99\%$ recombination only when $\delta v \lesssim \delta v^{zpf}$, as shown in Fig. \ref{fig:10b}. However, these results can change if we vary the initial wave-packet width. For example, if we choose $\sigma_0=2\times10^{-10}\,\,\mathrm{m}$, the interference contrast remains at $99\%$ recombination as long as $\delta x < 10^2\times \delta x^{zpf}$ and $\delta v < 10^{-1}\times \delta v^{zpf}$. Although this choice allows for a much larger initial position deviation, it imposes a more stringent requirement on the initial velocity deviation, making it extremely difficult to achieve experimentally. If we further increase the initial wave-packet width, we expect a similar trend due to the Heisenberg uncertainty principle, with the threshold for the initial position deviation increasing while that for the initial velocity deviation decreases. Therefore, for this protocol, we suggest using $\sigma_0=2\times10^{-11}\,\,\,\mathrm{m}$, as it provides the most relaxed requirements on both the initial position and velocity deviations. Nevertheless, achieving this initial wave-packet width still requires a highly effective cooling system to prepare the nanodiamond in the required initial state before the SGI protocol begins.

\section{conclusion}\label{Sec9}

In this study, we investigate the spatial superposition of a massive object generated using a Stern–Gerlach interferometry (SGI) protocol based on a Mexican-hat or double-well potential. This study considers a spin-embedded nanodiamond. The proposed SGI protocol consists of three stages, each involving either a linear or a nonlinear external magnetic field to confine the nanodiamond in a harmonic and then on a Mexican-hat potential, respectively. These potentials serve distinct purposes. The harmonic potential generates a small spatial superposition and recombines the wave packets at the end of the protocol. Meanwhile, the Mexican-hat potential enhances and then reduces the spatial separation of the superposed wave packets. The proposed SGI protocol is designed to generate a spatial superposition over a relatively short time.

For a nanodiamond particle with a mass of $10^{-15}\,\mathrm{kg}$, the maximum spatial superposition size is approximately $\sim400\,\mathrm{\mu m}$, with a total protocol duration of $0.305\,\mathrm{s}$. This maximum spatial superposition size can be further changed by varying the width of the Mexican-hat potential, characterised by the separation between its two potential minima. For example, decreasing the nonlinear magnetic field gradient from $5\times 10^{6}\,\,\mathrm{T/m^2}$ to $5\times 10^{5}\,\,\mathrm{T/m^2}$ increases the separation between the two potential minima. Consequently, the maximum spatial superposition size also increases, reaching $1264.9\,\mathrm{\mu m}$. In addition to the nonlinear magnetic field gradient, varying the bias magnetic field can also change the width of the Mexican-hat potential. The total duration of the SGI protocol depends not only on the shape of the Mexican-hat potential but also on the dynamics of the nanodiamond particle during Stages I and III. The maximum spatial superposition size obtained in this study exceeds those reported in previous studies \cite{Zhou:2024spin,Moorthy:2025,Rizaldy:2026cln}.

Along with investigating the maximum spatial superposition size, we also calculate the interference contrast to determine whether the wave packets can be recombined at the end of the SGI protocol. In this analysis, we consider two factors that could prevent wave-packet recombination. The first is fluctuations in the linear or nonlinear magnetic field gradients. The second is initial position or velocity deviations at the start of the SGI protocol. Our results show that the wave packets can still achieve approximately $99\%$ recombination if the noise-to-signal ratio of the magnetic-field gradient fluctuations is below $\delta \eta_{nl}/\eta_{nl}\lesssim10^{-9}$ for the nonlinear magnetic-field gradient and $\delta \eta_l/\eta_l\lesssim10^{-7}$ for the linear magnetic-field gradient. For initial position and velocity deviations, the wave packets can still achieve $99\%$ recombination as long as $\delta x <10\times \delta x^{zpf}$ and $\delta v \lesssim \delta v^{zpf}$. Therefore, we can still achieve a high degree of contrast as long as the magnetic-field gradient fluctuations and initial deviations remain relatively small. 

In this study, we consider only the centre-of-mass dynamics of the nanodiamond particle containing an NV centre, without accounting for its rotational dynamics. Indeed, when the rotational degrees of freedom are taken into account, the nanodiamond's wave function may not recombine perfectly at the end of the protocol \cite{stickler2021quantum, japha2021unified, Japha:2022}, requiring gyroscopic stability provided in 
\cite{Zhou:2024pdl,Rizaldy:2024viw}. However, a precise amount of rotation will require a separate study. Therefore, investigating the effects of rotational dynamics on the SGI protocol based on a Mexican-hat potential represents a possible direction for future research.

\begin{acknowledgments}
S.B. would like to acknowledge EPSRC grants
(EP/N031105/1, EP/S000267/1, and EP/X009467/1) and
grant ST/W006227/1. A.G. S.B. and A.M.’s research are funded
by the Gordon and Betty Moore Foundation through Grant
GBMF12328, DOI 10.37807/GBMF12328. This material is
based on work supported by the Alfred P. Sloan Foundation
under Grant No. G-2023-21130. A.G. also acknowledges support from NSF grants PHY-2409472 and PHY-2111544, DARPA, and the W.M. Keck Foundation. R.R. is supported by Beasiswa Indonesia Bangkit and Lembaga Pengelola Dana Pendidikan (BIB LPDP) of the Ministry of Religious Affairs of Indonesia.

\end{acknowledgments}

\bibliographystyle{apsrev4-2}
\bibliography{ref.bib}

\onecolumngrid

\appendix

\section{Wave Packet Evolution}\label{ApenA}
In this appendix, we present the derivation of the wave function of the nanodiamond particle under the influence of linear and nonlinear magnetic fields. The result obtained here is the same as that used in Section \ref{Sec7}. To derive this wave function, we employ the path integral method
\begin{equation}\label{eq:A1}
\psi(x,t)=\int\,dx'\,\,K(x,t;x',0)\,\psi(x',0),
\end{equation}
where $\psi(x',0)$ denotes the initial wave function and $K(x,t;x',0)$ is the propagator, which can be obtained using the Van Vleck–Pauli–Morette formula~\cite{VanVleck1928,Pauli1951,Morette1951,DeWittMorette1976},
\begin{equation}\label{eq:A2}
K(x_f,t_f;x_i,t_i)=\sqrt{\frac{i}{2\pi \hbar}\,\frac{\partial^2 S}{\partial x_f\,\partial x_i}}\,\,\exp \left[\frac{i}{\hbar}\,S\right],
\end{equation}
where $S$ denotes the classical action, defined as
\begin{eqnarray}
S=\int^{t_f}_{t_i}\,dt\,\mathcal{L}(t).
\end{eqnarray}
Thus, the wave function can be determined once the equation of motion of the nanodiamond particle and its initial wave function are known.

As explained in Section \ref{Sec7}, the initial wave function considered in this study is chosen to be a GSWP. Meanwhile, the equation of motion of the nanodiamond particle depends on the type of magnetic field applied. When a linear magnetic field is applied, the equation of motion corresponds to that of a particle trapped in a harmonic oscillator potential. Conversely, when a nonlinear magnetic field is applied, the equation of motion corresponds to that of a particle trapped in a Mexican-hat potential. Therefore, the following discussion is divided into two parts, each corresponding to one of these two types of potentials.

\subsection{Mexican-hat Potential}\label{ApenA1}

In this part, we examine the wave function when the nonlinear magnetic field is applied, corresponding to the case in which the nanodiamond particle is trapped in a Mexican-hat potential. The equation of motion of the nanodiamond particle in this potential is given by
\begin{eqnarray}\label{eq:A4}
\frac{d^2 x}{dt^2} &=&\left(\omega^2_{nl}-\omega^2_x\right)\,x-2\kappa^2_{nl}\,x^3,\nonumber\\
&=&\omega^2_{nlx}\,x-2\kappa^2_{nl}\,x^3
\end{eqnarray}
where $\omega^2_{nlx}=\omega^2_{nl}-\omega^2_x$. As explained in Section \ref{Sec7}, the wave function in this potential is treated using an effective description in which the Mexican-hat potential is divided into two regions (see Fig. \ref{fig:8}). Each region has a different wave function, although both can be effectively expressed in the form of a GSWP.

\subsubsection{First Region}

Consider the first region (labeled as ``DW1''), which lies within the range $|x|<x_{\min}$. In general, the equation of motion in this region is given by equation (\ref{eq:A4}). However, since $|x|<x_{\min}$, the linear term on the right-hand side of equation (\ref{eq:A4}) dominates over the cubic term. Therefore, the wave function in this region can be approximated by that of a particle trapped in an inverted harmonic oscillator potential. Accordingly, to obtain the wave-function expression, equation (\ref{eq:A4}) can be simplified to
\begin{eqnarray}\label{eq:A5}
\frac{d^2 x}{dt^2}\approx\omega^2_{nlx}\,x.
\end{eqnarray}
This is the equation of motion for an inverted harmonic oscillator, whose solution can be expressed in terms of hyperbolic functions. By imposing the initial condition $x(t=0)=x_i$ and the final condition $x(t_f)=x_f$, the solution to Eq. (\ref{eq:A5}) can be written as
\begin{eqnarray}
x(t)=x_i\,\cosh (\omega_{nlx} t)+\left(\frac{x_f-x_i\,\cosh(\omega_{nlx} t_f)}{\sinh (\omega_{nlx} t_f)}\right)\,\sinh(\omega_{nlx} t).
\end{eqnarray}

Next, we determine the wave function in the first region using the path integral method, as given in Eq. (\ref{eq:A1}). To this end, we first consider the Lagrangian corresponding to the equation of motion in Eq. (\ref{eq:A5}), which is given by
\begin{eqnarray}
\mathcal{L}(t)=\frac{1}{2}\,\,m\,\left(\frac{d\,x(t)}{d t}\right)^2+\frac{1}{2}\,m\,\omega^2_{nlx}\,x^2(t).
\end{eqnarray}
Based on this Lagrangian, the classical action can be obtained as
\begin{eqnarray}\label{eq:A8}
S&=&\int^{t_f}_0\,dt\,\,\mathcal{L}(t)\nonumber\\
&=&\frac{m\,\omega_{nlx}}{2\,\sinh(\omega_{nlx}t)}\,\,\bigg[(x^2_f+x^2_i)\,\cosh(\omega_{nlx} t_f)-2\,x_f\,x_i\bigg]
\end{eqnarray}
The Van Vleck–Pauli–Morette propagator~\cite{VanVleck1928,Pauli1951,Morette1951,DeWittMorette1976} can be calculated by substituting Eq. (\ref{eq:A8}) into Eq. (\ref{eq:A2}), yielding
\begin{eqnarray}\label{eq:A9}
K(x,\,t;\,x',\,0)=\sqrt{\frac{m\,\omega_{nlx}}{i\,2\,\pi\,\hbar\,\sin(\omega_{nlx} t)}}\,\exp\left[\left(\frac{i\,m\,\omega_{nlx}}{2\,\hbar\,\sinh(\omega_{nlx}t)}\right)\,\,(x^2+x'^2)\,\cosh(\omega_{nlx} t_f)-2\,x\,x'\right].
\end{eqnarray}
The initial wave function is chosen to be a Gaussian wave packet (GSWP), given by
\begin{eqnarray}
\psi(x',0)=N_0\,\,\exp \left\{ -\frac{(x'-x_0)^2}{4\,{\sigma_0}^2}+i\,\left(\frac{a_0}{4}\,{x'}^2+b_0\,x'+c_0\right)\right\}.
\end{eqnarray}
By substituting this initial wave function and the propagator given in Eq. (\ref{eq:A9}) into Eq. (\ref{eq:A1}), the wave function in first region of the Mexican-hat potential can be obtained.

Upon introducing the definitions
\begin{eqnarray}
v_{nlt}&=&\sqrt{\frac{\hbar\,\,\sinh (\omega_{nlx}\,t)}{2\,\,m\,\omega_{nlx}\,\cosh (\omega_{nlx}\,t)}},\\
N(t)&=&N_0\,\sqrt{\frac{m\,\omega_{nlx}}{i\,2\pi\,\hbar\,\sinh (\omega_{nlt} t)}}\,\,\sqrt{\frac{4\,\pi}{1/\sigma^2_0-i\,\left(1/v^2_{nlt}+a_0\right)}}\,e^{i\,c_0},
\end{eqnarray}
the wave function in the first region can be effectively expressed in the form of a GSWP as follows
\begin{eqnarray}\label{eq:A13}
\psi(x,t)=N(t)\,\exp \left\{-\frac{(x-x_c)^2}{4\,\sigma^2(t)}\,+\,i\,\left(\frac{a(t)}{4}\,x^2+b(t)\,x+c(t)\right)\right\}.
\end{eqnarray}
The parameters determining the real part of the wave function exponent are given by
\begin{eqnarray}
\sigma^{DW1}(t)&=&\sigma_0\,\,\Bigg[\left(\frac{a_0\,\hbar}{2\,m\,\omega_{nlx}}\,\,\sinh (\omega_{nlx}\,t)+\cosh (\omega_{nlx}\,t)\right)^2+\frac{\hbar^2}{4\,m^2\,\omega^2_{nlx}\,\sigma^4_0}\,\,\sinh^2 (\omega_{nlx}\,t)\Bigg]^{1/2}\label{eq:A14}\\
x^{DW1}_c(t)&=&\frac{\hbar\,a_0\,x_0}{2\,m\,\omega_{nlx}}\sinh (\omega_{nlx}\,t)+x_0\,\cosh (\omega_{nlx}\,t)+\frac{\hbar\,b_0}{m\,\omega_{nlx}}\,\,\sinh (\omega_{nlx} t),\nonumber\\
\end{eqnarray}
where $x^{DW1}_c(t)$ and $\sigma^{DW1}(t)$ represent the position of the classical equation of motion and the time evolution of the wave packet width, respectively. Meanwhile, the parameters that determine the imaginary part of the wave function exponent are given by
\begin{eqnarray}
a^{DW1}(t)&=&\frac{1}{v^2_t}-\frac{1+a_0\,v_{nlt}^2}{4\,v_{nlt}^6\,\cos^2(\omega_l\,t)\,\,\left[\left(\frac{1}{v_{nlt}^2}+a_0\right)^2+\frac{1}{\sigma^4_0}\right]},\\
\nonumber\\
b^{DW1}(t)&=&\frac{2\,b_0\,\sigma^4_0-v^2_{nlt}\,\left(x_0-2\,a_0\,b_0\,\sigma^4_0\right)}{2\,\cos (\omega_l\,t)\,\,\left[\sigma^4_0+2\,a_0\,v^2_{nlt}\,\sigma^4_0+v^4_{nlt}\,(1+a^2_0\,\sigma^4_0)\right]}\label{eq:A17}\\
\nonumber\\
c^{DW1}(t)&=&\frac{x^2_0+x_0\,v^2_{nlt}\,(4\,b_0+a_0\,x_0)-4\,b^2_0\,\sigma^4_0\,\,\left(1+a_0\,v^2_{nlt}\right)}{4\,v^2_{nlt}\,\sigma^4_0\,\,\left[\left(\frac{1}{v_{nlt}^2}+a_0\right)^2+\frac{1}{\sigma^4_0}\right]}.
\end{eqnarray}
The superscript ``DW1'' in these parameters indicates that the wave packet corresponds to the first region of the Mexican-hat (or double-well) potential.

\subsubsection{Second Region}

For the second region (labeled as ``DW2''), which lies within the range $|x|\geq x_{\min}$, we introduce a new local coordinate defined as
\begin{equation}\label{eq:A19}
x=\pm\,x_{min}+X.
\end{equation}
The $\pm$ signs correspond to the right and left sides of the potential minimum points, respectively. This coordinate transformation allows us to show that the equation of motion of a particle trapped in the Mexican-hat potential in this region can be approximated by that of a harmonic oscillator. This approximation is then used to derive the corresponding wave function. To this end, we rewrite equation (\ref{eq:A4}) in terms of the new coordinate $X$. By substituting equation (\ref{eq:A19}) into equation (\ref{eq:A4}), we obtain
\begin{eqnarray}\label{eq:A20}
\frac{d^2 X}{dt^2}&=&-2\omega^2_{nlx}\,X\,\mp\,\sqrt{18\,\kappa^2_{nl}\,\omega^2_{nlx}}\,X^2-2\,\kappa^2_{nl}\,X^3\nonumber\\
&\approx&-2\,\omega^2_{nlx}\,X
\end{eqnarray}
Here, the approximation is made by assuming that the linear term on the right-hand side of Eq. (\ref{eq:A20}) dominates over the quadratic and cubic terms. Consequently, the equation of motion can be simplified to
\begin{equation}\label{eq:A21}
\frac{d^2 X}{dt^2}=-2\,\omega^2_{nlx}\,X.
\end{equation}
This is the equation of motion for a harmonic oscillator whose equilibrium point is located at $X=0$, corresponding to $x=\pm x_{\min}$. This simplified equation of motion is subsequently used to obtain the approximate wave function in the second region.

Before examining the wave function, we first rewrite Eq. (\ref{eq:A21}) in terms of the coordinate $x$. This is achieved by substituting Eq. (\ref{eq:A19}) into Eq. (\ref{eq:A21}), yielding
\begin{eqnarray}\label{eq:A22}
\frac{d^2 x}{dt^2}&=&-2\,\omega^2_{nlx}\,\left(x\,\pm\,x_{min}\right).\nonumber\\
&=&-2\,\omega^2_{nlx}\,x+F_0,
\end{eqnarray}
where $F_0\equiv\pm2\,x_{min}\,\left(\omega^2_{nl}-\omega^2_x\right)$. The Lagrangian that gives rise to this equation of motion is
\begin{eqnarray}
\mathcal{L}(t)=\frac{1}{2}\,\,m\,\left(\frac{d\,x(t)}{d t}\right)^2-m\,\omega^2_{nlx}\,x^2(t)+m\,F_0\,x(t).
\end{eqnarray}
Next, the wave function can be obtained by following the same procedure as that used for the first region. As in the first region, the wave function can also be expressed in the GSWP form given by Eq. (\ref{eq:A13}). However, the parameters appearing in the real part of the wave function exponent are given by
\begin{eqnarray}
\sigma^{DW2}(t)&=&\sigma_0\,\,\Bigg[\left(\frac{a_0\,\hbar}{2\sqrt{2}\,\,m\,\omega_{nlx}}\,\,\sin (\sqrt{2}\,\omega_{nlx}\,t)+\cos (\sqrt{2}\,\omega_{nlx}\,t)\right)^2+\frac{\hbar^2}{8\,m^2\,\omega^2_{nlx}\,\sigma^4_0}\,\,\sin^2 (\sqrt{2}\,\omega_{nlx}\,t)\Bigg]^{1/2},\label{eq:A24}
\\
\nonumber\\
x^{DW2}_c(t)&=&\frac{a_0\,x_0\,\,\hbar}{2\sqrt{2}\,m\,\omega_{nlx}}\,\,\sin (\sqrt{2}\,\omega_{nlx}\,t)+x_0\,\cos (\sqrt{2}\,\omega_{nlx}\,t)+\frac{\hbar\,b_0}{\sqrt{2}\,m\,\omega_{nlx}}\,\,\sin (\sqrt{2}\,\omega_{nlx} t)+\frac{F_0\,\left(1-\cos (\sqrt{2}\,\omega_{nlx} t)\right)}{2\,\omega^2_{nlx}},\label{eq:A25}\nonumber\\
\end{eqnarray}
As in the first region, $x^{DW2}_c(t)$ and $\sigma^{DW2}(t)$ represent the position of the classical equation of motion and the wave packet width, respectively. Meanwhile, the parameters that determine the imaginary part of the wave function exponent are given by
\begin{eqnarray}
a^{DW2}(t)&=&\frac{1}{u^2_{nlt}}-\frac{1+a_0\,u^2_{nlt}}{4\,u^6_{nlt}\,\cos^2(\sqrt{2}\,\omega_{nlx}\,t)\,\left[\left(\frac{1}{u^2_{nlt}}+a_0\right)^2+\frac{1}{\sigma^4_0}\right]}\\
\nonumber\\
b^{DW2}(t)&=&\frac{2\,b_0\,\sigma^4_0-u^2_{nlt}\,\left(x_0-2\,a_0\,b_0\,\sigma^4_0\right)}{2\,\cos (\sqrt{2}\omega_{nlx}\,t)\,\,\left[\sigma^4_0+2\,a_0\,u^2_{nlt}\,\sigma^4_0+u^4_{nlt}\,(1+a^2_0\,\sigma^4_0)\right]}+b_F(F_0,t),\label{eq:A27}\\
\nonumber\\
c^{DW2}(t)&=&\frac{x^2_0+x_0\,u^2_{nlt}\,(4\,b_0+a_0\,x_0)-4\,b^2_0\,\sigma^4_0\,\,\left(1+a_0\,u^2_{nlt}\right)}{4\,u^2_{nlt}\,\sigma^4_0\,\,\left[\left(\frac{1}{u_{nlt}^2}+a_0\right)^2+\frac{1}{\sigma^4_0}\right]}+c_F(F_0,t),
\end{eqnarray}
with
\begin{eqnarray}
b_F(F_0,t)&=&F_0\,\left(1-\cos \left(\sqrt{2}\,\omega_{nlx} t\right)\right)\,\,\left[\frac{\cos\left(\sqrt{2}\,\omega_{nlx} t\right)\,\,\left(u^4_{nlt}+\sigma^4_0\,\left(1+a_0\,u_{nlt}\right)^2\right)+\sigma^4_0\,\left(1+a_0\,u^2_{nlt}\right)}{4\,\omega^2_{nlx}\,\cos^2 \left(\sqrt{2}\,\omega_{nlt} t\right) \left(u^6_{nlt}+u^2_{nlt}\,\sigma^4_0\,\left(1+a_0\,u_{nlt}\right)^2\right)}\right]\\
\nonumber\\
\nonumber\\
c_F(F_0)&=&F_0\,\left(1-\cos \left(\sqrt{2}\,\omega_{nlx} t\right)\right)\,\,\left[\frac{x_0\,u^2_{nlt}-b_0\,\sigma^4_0\,\left(1+a_0\,u^2_{nlt}\right)}{2\,\omega^2_{nlx}\,\cos \left(\sqrt{2}\,\omega_{nlx} t\right)\,\left(u^4_{nlt}+\sigma^4_0\,(1+a_0\,u_{nlt}\right)^2}\right]+\frac{m\,F^2_0\,t}{4\hbar\omega^2_{nlx}}\nonumber\\
&\,\,&-F^2_0\,\left(1-\cos \left(\sqrt{2}\,\omega_{nlx} t\right)\right)\left[\frac{\cos \left(\sqrt{2}\,\omega_{nlx} t\right)\,u^4_{nlt}}{16\,\omega^4_{nlx}\,u^2_{nlt}\,\cos^2 \left(\sqrt{2}\,\omega_{nlx} t\right) \left(u^4_{nlt}+\sigma^4_0\,\left(1+a_0\,u_{nlt}\right)^2\right) }\right]\nonumber\\
&\,\,&-F^2_0\,\left(1-\cos \left(\sqrt{2}\,\omega_{nlx} t\right)\right)\left[\frac{\sigma^4_0\,\left(1+\cos \left(\sqrt{2}\,\omega_{nlx} t\right)\, a_0\,u^2_{nlt}\right)\left(1+a_0\,u^2_{nlt}\right)}{16\,\omega^4_{nlx}\,u^2_{nlt}\,\cos^2 \left(\sqrt{2}\,\omega_{nlx} t\right) \left(u^4_{nlt}+\sigma^4_0\,\left(1+a_0\,u_{nlt}\right)^2\right) }\right]
\end{eqnarray}
where
\begin{eqnarray}
u_{nlt}&=&\sqrt{\frac{\hbar\,\,\sin (\sqrt{2}\,\omega_{nlx}\,t)}{2\,\sqrt{2}\,\,m\,\omega_{nlx}\,\cos (\sqrt{2}\,\omega_{nlx}\,t)}}
\end{eqnarray}
The superscript "DW2'' indicates that these parameters are associated with the wave function in the second region of the Mexican-hat (or double-well) potential. Note that, at the boundary between regions DW1 and DW2, $B_F(F_0,t)\approx 0$. Therefore, this term can be neglected in Eq. (\ref{eq:A27}) when calculating the contrast. 

Both wave packets meet at $x=\pm x_{\min}$ at two different times, namely, $t=t^{(1)}_{\min}\simeq0.1617\,\,\mathrm{s}$ and $t=t^{(2)}_{\min}\simeq0.1933\,\,\mathrm{s}$. At these two times, the wave-packet width and classical position in region DW1 are nearly equal to those in region DW2. This can be seen from equations (\ref{eq:A24}) and (\ref{eq:A25}). Using the value of $\omega_{nl}$ given in Table \ref{tab:1}, we have
\begin{eqnarray}
\sin \big(\sqrt{2}\,\omega_{nlx}\,t\big)\approx0,\,\,\,\,\,\,\,\,\,\,\,\,\,\,\,\,\, \text{and} \,\,\,\,\,\,\,\,\,\,\,\,\,\,\,\,\, \cos \big(\sqrt{2}\,\omega_{nlx}\,t\big)\approx\pm1. 
\end{eqnarray}
Consequently, we obtain  $\sigma^{DW2}\approx\sigma_0$ and $x^{DW2}_c\approx x_0$. In this case, the initial wave-packet width $(\sigma_0)$ and classical position $(x_0)$ in the subsequent region DW2 are given by the wave-packet width ($\sigma^{DW1}$) and classical position ($x^{DW1}_c$) from the preceding region (DW1), respectively.

\subsection{Harmonic Potential}\label{ApenA2}
For the harmonic oscillator potential, the wave function can be obtained by following the same procedure as before. The corresponding Lagrangian is given by
\begin{eqnarray}
\mathcal{L}(t)=\frac{1}{2}\,\,m\,\left(\frac{d\,x(t)}{d t}\right)^2-\frac{1}{2}\,m\,\omega^2_{lx}\,x^2(t).
\end{eqnarray}
This Lagrangian leads to the equation of motion for a harmonic oscillator. Accordingly, the wave function takes the form of a Gaussian-Shaped Wave Packet (GSWP), as given by Eq. (\ref{eq:A13}). The parameters that determine the real part of the wave-function exponent are given by
\begin{eqnarray}
\sigma^H(t)&=&\sigma_0\,\,\Bigg[\left(\frac{a_0\,\hbar}{2\,m\omega_{lx}}\,\,\sin (\omega_{lx}\,t)+\cos (\omega_{lx}\,t)\right)^2+\frac{\hbar^2}{4\,m^2\,\omega^2_{lx}\,\sigma^4_0}\,\,\sin^2 (\omega_{lx}\,t)\Bigg]^{1/2}\label{eq:A33}
\\
\nonumber\\
x^H_c(t)&=&\frac{\hbar\,a_0\,x_0}{2\,m\,\omega_{lx}}\sin (\omega_{lx}\,t)+x_0\,\cos (\omega_{lx}\,t)+\frac{\hbar\,b_0}{m\,\omega_{lx}}\,\,\sin (\omega_{lx} t),\nonumber\\
\end{eqnarray}
where $\omega^2_{lx}=\omega^2_l+\omega^2_x$. Meanwhile, the parameters determining the imaginary part of the wave-function exponent are given by
\begin{eqnarray}
a^H(t)&=&\frac{1}{u^2_{lt}}-\frac{1+a_0\,u_{lt}^2}{4\,u_{lt}^6\,\cos^2(\omega_{lx}\,{lt})\,\,\left[\left(\frac{1}{u_{lt}^2}+a_0\right)^2+\frac{1}{\sigma^4_0}\right]},\label{eq:A35}\\
\nonumber\\
b^H(t)&=&\frac{2\,b_0\,\sigma^4_0-u^2_{lt}\,\left(x_0-2\,a_0\,b_0\,\sigma^4_0\right)}{2\,\cos (\omega_{lx}\,t)\,\,\left[\sigma^4_0+2\,a_0\,u^2_{lt}\,\sigma^4_0+u^4_{lt}\,(1+a^2_0\,\sigma^4_0)\right]}\label{eq:A36}\\
\nonumber\\
c^H(t)&=&\frac{x^2_0+x_0\,u^2_{lt}\,(4\,b_0+a_0\,x_0)-4\,b^2_0\,\sigma^4_0\,\,\left(1+a_0\,u^2_{lt}\right)}{4\,u^2_{lt}\,\sigma^4_0\,\,\left[\left(\frac{1}{u_{lt}^2}+a_0\right)^2+\frac{1}{\sigma^4_0}\right]},\label{eq:A37}
\end{eqnarray}
with 
\begin{eqnarray}
u_{lt}=\sqrt{\frac{\hbar\,\,\sin (\omega_{lx}\,t)}{2\,m\,\omega_{lx}\,\cos (\omega_{lx}\,t)}}.
\end{eqnarray}
The superscript "H'' indicates that the corresponding wave function is associated with the harmonic potential.

\section{Analytical Solution for The Maximum Spatial Superposition}\label{ApenB}

In this Appendix, we examine the analytical calculation of the maximum spatial superposition size in the proposed SGI protocol. The maximum spatial superposition size is generally determined primarily by Stage II, during which the Mexican-hat potential is applied. The maximum spatial superposition occurs when the nanodiamond particle reaches its turning point, as illustrated in Fig. \ref{fig:3a}. The distance between the turning points of the two wave packets corresponds to the maximum spatial superposition size. Therefore, to calculate the maximum spatial superposition size, we first need to determine the turning-point positions of the nanodiamond particle during Stage II.

To do so, we first consider the acceleration of the nanodiamond particle, which is obtained from the potential energy in equation (\ref{pot-0}), as follows
\begin{eqnarray}
\frac{d^2x}{dt^2}&=&-\frac{1}{m}\,\frac{\partial \,U_{nl}(x,0)}{\partial x}\nonumber\\
&=&\Big(\omega^2_{nl}-\omega^2_x\Big)\,x-2\,\kappa^2_{nl}\,x^3\nonumber\\
&\approx&\omega^2_{nl}\,x-2\kappa^2_{nl}\,x^3,
\end{eqnarray}
where, in the last step, we have used the condition $\omega_{nl}\gg\omega_x$ (see the caption of Fig. \ref{fig:2a}). Next, we express this equation in terms of the velocity of the nanodiamond particle during Stage II, defined as $\frac{dx}{dt}\equiv v_2$, yielding
\begin{eqnarray}
v_2\,\,\frac{d v_2}{dx}=\omega^2_{nl}\,x-2\,\kappa^2_{nl}\,x^3.
\end{eqnarray}
In this SGI protocol, both the position and velocity of the nanodiamond particle at the end of Stage I are approximately zero. Therefore, we can obtain the velocity $v_2$ as a function of position $(x)$ during Stage II by integrating the above equation
\begin{eqnarray}\label{eq:B3}
\int^{v_2}_0\,dv_2\,\,v_2&=&\int^x_{0}\,dx\,\,\left(\omega^2_{nl}\,x-2\,\kappa^2_{nl}\,x^3 \right)\nonumber\\
v_2&=&\sqrt{\omega^2_{nl}\,x^2-\kappa^2_{nl}\,x^4}.
\end{eqnarray}

At the turning point  $(x_{tp})$, the velocity of the nanodiamond particle becomes zero, i.e., $v_2(x_{tp})\approx0$. Thus, using equation (\ref{eq:B3}), we obtain the position of the turning point as
\begin{eqnarray}
\omega^2_{nl}-\kappa^2_{nl}\,x^2_{tp}&=&0\nonumber\\
x_{tp}&=&\pm\,\sqrt{\frac{\omega^2_{nl}}{\kappa^2_{nl}}}.
\end{eqnarray}
By substituting equations (\ref{omeganl}) and (\ref{kappanl}) into the above expression, we obtain
\begin{eqnarray}
x_{tp}=\pm\,\sqrt{\frac{2\,B_{0(nl)}}{\eta_{nl}}}.
\end{eqnarray}
The maximum spatial superposition size is therefore given by $2\,|x_{tp}|$. The resulting expression is consistent with the values presented in Tables \ref{tab:2}, \ref{tab:3}, and \ref{tab:4}.

\end{document}